\let\KernelLabel\label
\documentclass[aps,prl,reprint,superscriptaddress]{revtex4-2}
\let\label\KernelLabel
\usepackage{graphicx}
\usepackage{microtype}
\usepackage{amsmath,amssymb}
\usepackage{mathrsfs}
\usepackage{hyperref}
\usepackage{orcidlink}
\hypersetup{hidelinks,pdftitle={Horizon Resonances Give Black Holes Cubic Love Numbers},pdfauthor={Alan Zhang}}
\makeatletter
\newenvironment{smtable}{\par\addvspace{9pt}\noindent\begin{minipage}{\textwidth}\small\def\@captype{table}\centering}{\end{minipage}\par\addvspace{9pt}}
\newenvironment{smfigure}{\par\addvspace{7pt}\noindent\begin{minipage}{\textwidth}\def\@captype{figure}\centering}{\end{minipage}\par\addvspace{7pt}}
\def\bibsection{\par\begingroup\baselineskip16\p@\bib@device{\hsize}{72\p@}\endgroup\nobreak\@nobreaktrue\addvspace{6\p@}}
\makeatother
\newcommand{\QQ}{\mathcal Q}
\newcommand{\OO}{\mathcal O}
\newcommand{\DD}{\mathcal D}
\newcommand{\av}[1]{\langle #1\rangle}
\newcommand{\tf}{\mathrm{TF}}
\newcommand{\tr}{\operatorname{tr}}
\newcommand{\diag}{\operatorname{diag}}
\newcommand{\smhead}[1]{\par\addvspace{4pt}\noindent\textit{#1.}\enspace\ignorespaces}

\newcommand{\dd}{\mathrm d}

\newcommand{\unit}{\mathbf 1}
\begin{document}

\title{Horizon Resonances Give Black Holes Cubic Love Numbers}

\author{Alan Zhang\orcidlink{0009-0000-1187-0755}}
\email{zhana142@mcmaster.ca}
\affiliation{Department of Physics and Astronomy, McMaster University, Hamilton, Ontario L8S 4M1, Canada}
\affiliation{Perimeter Institute for Theoretical Physics, Waterloo, Ontario N2L 2Y5, Canada}

\begin{abstract}
Linear theory suggests that a static tide induces no multipole moment in a nonrotating black hole and leaves its horizon smooth even at extremality. We show that one resonance at third order in the tide undoes both. In four-dimensional Einstein-Maxwell theory a misaligned quadrupole and octupole suffice. A Schwarzschild cubic Love number fixes the coefficient of a logarithm on an extremal charged horizon under the same tide. The relation extends to all subextremal charges. With a nonzero horizon quadrupole, the fields are smooth up to the horizon precisely when all free moments share an axis.
\end{abstract}

\maketitle

\textit{Introduction}---A Schwarzschild black hole has no electric field. Yet its response to a gravitational tide predicts a logarithm in the electromagnetic field invariant on an extremal charged horizon. What connects the two measurements?

Love numbers relate the induced moments of a body to the applied tide~\cite{RodriguezSantoniSolomon2026,Chakraborty:2026qru} and enter its effective action as tidal couplings~\cite{Goldberger:2004jt}. In four dimensions the linear static Love numbers vanish for Schwarzschild~\cite{Binnington:2009bb,Damour:2009vw} and Reissner-Nordstr\"om~\cite{Pereniguez:2021xcj,Rai:2024lho,Kehagias:2024yzn}. For Schwarzschild this persists at quadratic order~\cite{Riva:2023rcm,Iteanu:2024dvx} and to all orders for axisymmetric tides~\cite{Gurlebeck:2015xpa,Combaluzier-Szteinsznaider:2024sgb,Kehagias:2024rtz}.

Static perturbations of extremal Reissner-Nordstr\"om have integer radial exponents~\cite{HKS2022AdS,ChenDeRhamTolley2025}. The regular linear modes admit Taylor expansions, unlike the fractional powers possible in other dimensions or in anti-de Sitter space~\cite{HKS2022AdS,HorowitzSantos2024}. The question here concerns radial smoothness in a static field, distinct from the growth of transverse derivatives in time~\cite{Aretakis:2011ha}.

\begin{figure}[t]
\centering
\includegraphics[width=\columnwidth]{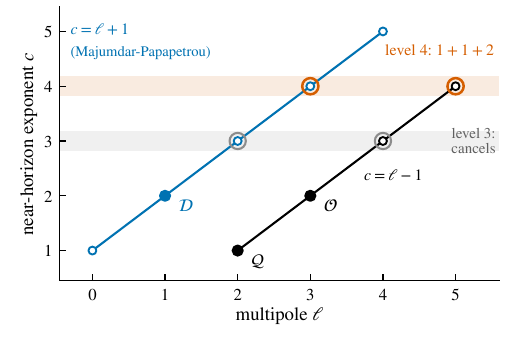}
\caption{Static modes scale as $r^c$ with affine distance $r$ from the extremal horizon. Two quadrupoles $\mathcal Q$ and an octupole $\mathcal O$ drive degrees three and five at radial level $1+1+2=4$ (orange). At level three (gray) the projections vanish. The dipole $\mathcal D$ shares level two with $\mathcal O$.}
\label{fig:towers}
\end{figure}

Integer exponents also permit resonances. A product of modes can drive a free mode at its own radial exponent (Fig.~\ref{fig:towers}). A nonzero projection then generates a logarithm~\cite{BanadosSchwimmerTheisen2006,ZhangZhouLong}. Below extremality the horizon stays regular and the resonance leaves a decaying field outside the hole.

Bucciotti found a cubic response to a pure octupole~\cite{Bucciotti:2026ydb}. The first version of this Letter gave the mixed quadrupole-octupole couplings and their charge dependence. Parra-Martinez and Podo independently obtained the same couplings for Schwarzschild~\cite{Parra-Martinez:2026uul} and showed how a response nonanalytic in the mass respects the symmetry of Ref.~\cite{Parra-Martinez:2025bcu}.

\textit{One resonance, two measurements}---For a nonrotating hole of mass $M$ and charge $Q$, use $M$ as the unit of length and set
\begin{equation}
 z=Q/M,\qquad k=\sqrt{1-z^2},\qquad \varrho=R/M-1 ,
 \label{eq:units}
\end{equation}
where $R$ is the background areal radius. In the electrovacuum region inside the sources the two applied gravitational tides perturb the lapse $N$ by
\begin{equation}
 \delta N_{\rm app}\sim A\varrho^2q(\vec n)+B\varrho^3o(\vec n).
 \label{eq:inputs}
\end{equation}
Here $\vec n$ is a unit direction and $q,o$ are nonzero real harmonics of degrees two and three. No electric tide is applied. Varying $A,B$ separately isolates the mixed term. In the mass frame, let $D_\ell$ multiply $A^2B\,\varrho^{-\ell-1}$ in the independent decaying branch of the lapse (Sec.~S2 of the Supplemental Material~\cite{SM}).

\begin{figure*}[t]
\centering
\includegraphics[width=\textwidth]{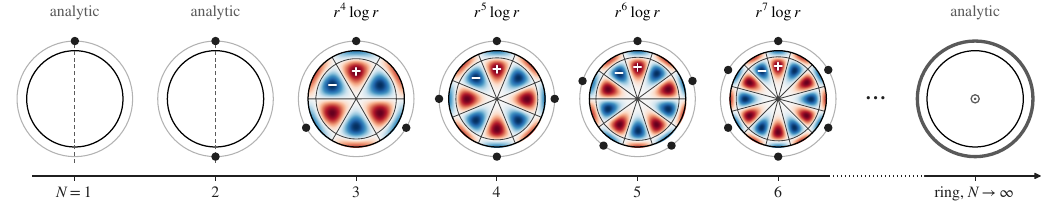}
\caption{From a supported companion to a ring. Dots mark equal sources. For $N\ge3$ the onset shown requires a nonzero quadrupole and a slow degree-$N$ mode. Each disk shows the leading logarithmic coefficient of $F^2$ on the northern hemisphere for unit horizon modes, normalized to unit peak magnitude. Signs alternate across the dark curves. The triangle includes degrees three and five.}
\label{fig:polygons}
\end{figure*}

At $Q=M$ we use Gaussian null coordinates with $v$ normalized to the Killing time of the applied lapse and $g_{vr}=1$. The transverse affine parameter $r$ equals $\varrho$ on the undistorted background. With $\Pi_j$ the degree-$j$ projection, define $\mathcal H_5$ from the Maxwell invariant in units of $M^{-2}$,
\begin{equation}
 \Pi_5 F^2\supset A^2B\,\mathcal H_5\,r^4\log r,\qquad F^2=F_{\mu\nu}F^{\mu\nu}.
 \label{eq:measurement}
\end{equation}
For the same $q,o$ at any $|z|<1$, we find
\begin{equation}
 D_5=\frac{4k^9}{11025}
 \left(1-\frac{2119k^2+544k^4}{8151}\right)\mathcal H_5 .
 \label{eq:bridge}
\end{equation}
The moment falls as $k^9$ even when a fourth derivative of $F^2$ diverges at extremality. The independent Schwarzschild coefficients of Ref.~\cite{Parra-Martinez:2026uul} thus give a prediction through Eq.~\eqref{eq:bridge} that we can test at the horizon.

\textit{The resonant projection}---In $a=A_v/r$, the free modes of degree $\ell$ occur at radial levels $c=\ell+1$ and, for $\ell\ge2$, $c=\ell-1$~\cite{Li:2018knr,Kolanowski:2021tje}. The growing fields in Eq.~\eqref{eq:inputs} give $\mathcal Q=-Aq$ and $\mathcal O=-4Bo/5$ on the horizon at linear order~\cite{SM}. Their cubic product $\mathcal Q^2\mathcal O$ reaches level four.

The Poisson bracket measures the oriented area spanned by two gradients on the unit sphere. Define
\begin{equation}
 L_q f=\vec n\cdot(\nabla q\times\nabla f),\qquad
 B_j=\Pi_j L_q o,\qquad j=2,4 .
 \label{eq:bracket}
\end{equation}
These are the only degrees present in $L_qo$. The degree-five logarithm in $a$ is $(19/396)\Pi_5 L_{\mathcal Q}^2\mathcal O$~\cite{SM}. Since $F_{rv}=\partial_r(ra)$ has unit background value, the logarithm in $F^2$ is $-20$ times that in $a$. Hence
\begin{equation}
 \mathcal H_5=\frac{76}{99}\Pi_5 L_q B_4 .
 \label{eq:H5}
\end{equation}
An equilateral triangle of equal sources gives $q=P_2(\cos\theta)$ and $o=\sin^3\theta\cos3\phi$ up to amplitudes. Its degree-five coefficient is
\begin{equation}
 \mathcal H_5=\frac{76}{11}(1-9\cos^2\theta)\,o.
 \label{eq:triangle}
\end{equation}
The Schwarzschild couplings predict the same $76/11$ [Eq.~\eqref{eq:empredict} in the End Matter]. No smooth coordinate change removes the logarithm in this scalar. The metric is $C^3$ but fails to be $C^4$. At a generic crossing an observer measures finite tidal forces, yet the second proper-time derivative of the tidal shear diverges logarithmically.

\begin{figure}[t]
\centering
\includegraphics[width=\columnwidth]{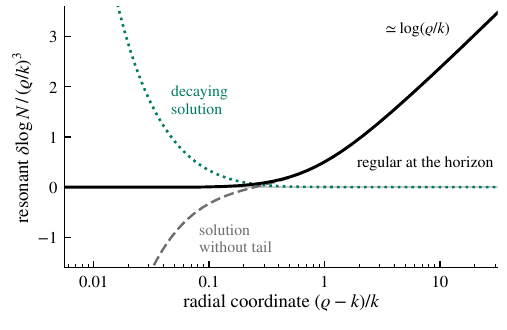}
\caption{Horizon regularity fixes the Love number. In the resonant $\ell=3$ perturbation of $\log N$, the solution without a tail (dashed) and the decaying branch (dotted) have opposite poles. Their sum (solid) is regular.}
\label{fig:regularity}
\end{figure}

\textit{How the moment is fixed}---Write $\Phi$ for the electric potential. A common M\"obius transformation of $\Phi\pm N$ charges a Schwarzschild seed of mass $k$ even without axial symmetry~\cite{Harrison:1968wue}. A purely gravitational tide on the charged hole requires both fields on the seed.

Put $t=\varrho/k$. The regular linear mode of $\delta\log N$ is proportional to $(t^2-1)P_\ell''(t)$. Through second order the reduced fields are polynomial~\cite{SM}. The cubic source can drive this same mode. Differentiation in degree gives the resonant solution
\begin{equation}
 W_\ell=\left.\partial_\nu
 \frac{(t^2-1)P_\nu''(t)}{\nu(\nu-1)p_\nu}\right|_{\nu=\ell},
 \label{eq:radial}
\end{equation}
where $P_\nu(t)\sim p_\nu t^\nu$ at large $t$. The solution grows as $t^\ell\log t$ and is regular at $t=1$. Its part with the opposite radial parity to $P_\ell$ decays as $t^{-\ell-1}$, with coefficient $8/105$ for $\ell=3$~\cite{Bucciotti:2026ydb,Parra-Martinez:2026uul}. Removing this branch leaves a pole at the horizon (Fig.~\ref{fig:regularity}).

At fixed nonzero charge the minimal point-source expansion is even under the formal continuation $k\to-k$. With growing data matched at a common scale, the two continuations agree through second order. Their first odd part solves the homogeneous linear equations. Removing the radial displacement gives gauge-invariant tails~\cite{SM}. A scale change adds a regular mode with no tail. At zero charge the separation follows from the radial parity in Fig.~\ref{fig:regularity}.

\begin{figure}[t]
\centering
\includegraphics[width=\columnwidth]{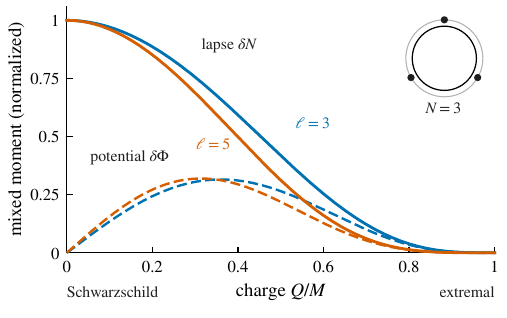}
\caption{Mixed moments for the triangle. The lapse (solid) and electric potential (dashed) are in units of the Schwarzschild lapse moment of each degree. The moments fall as $k^7$ and $k^9$ for degrees three and five, respectively.}
\label{fig:charge}
\end{figure}

Two quadrupoles combine through degrees zero, two and four. Only the last two can couple with the octupole to reach degree five. Requiring the response to vanish for coaxial inputs removes one linear combination. This leaves a single angular map, $\Pi_5 L_q B_4$, so the triangle fixes the coefficient for every shape. The three inputs supply $k^4$ and conversion of the tail supplies $k^5$. Transforming the gravitational and electric seed amplitudes gives the polynomial in Eq.~\eqref{eq:bridge} (Secs.~S3 and S5 of Ref.~\cite{SM}). The octupole instead falls as $k^7$ (Fig.~\ref{fig:charge}).

The throat gives an independent check. At degree five the cubic source drives a Legendre mode of $F^2$ with $c=4$. Normalized to unit $t^4\log t$, $\partial_\nu P_\nu(t)|_4$ has tail $(64/11025)t^{-5}$. In the overlap $k\ll\varrho\ll1$, match the lower orders and remove the radial displacement. Extract the coefficient of $A^2B\,\varrho^{-5}$ in $\Pi_5 F^2$. Matching its part odd in $k$ gives~\cite{SM}
\begin{equation}
 \underbrace{16 D_5}_{\text{exterior}}
 =\underbrace{\frac{64}{11025}k^9\mathcal H_5}_{\text{throat}}
 +O(k^{11}).
 \label{eq:overlap}
\end{equation}
Here the decaying electric potential is $D_5\varrho^{-4}$ to leading order per unit $A^2B$. Its derivative enters $\delta F^2$ with factor $-4$, giving the 16 on the left.

\textit{Which tides excite the resonance?}---At every subextremal charge the mixed octupole is
\begin{equation}
 D_3=-k^7\Pi_3 L_q(c_2 B_2+c_4 B_4).
 \label{eq:D3}
\end{equation}
Integration by parts gives the projection along $o$. Denoting a spherical average by angle brackets, we obtain
\begin{align}
 \mathcal P\equiv\langle o D_3\rangle
 &=k^7\big(c_2\langle B_2^2\rangle+c_4\langle B_4^2\rangle\big),\label{eq:squares}\\
 c_2&=\frac{16z^2(4+z^2)}{11025},\nonumber\\
 c_4&=\frac{8(2744+1541z^2+170z^4)}{1091475}.\nonumber
\end{align}
The degree-four square fixes the Schwarzschild worldline couplings in the ratio $18:-35:-10$ [Eq.~\eqref{eq:eft-love}]. Charge activates the degree-two square.

All three intermediate degrees can return an octupole. The common-axis zero leaves two coefficients. When $q=P_2(\cos\theta)$, $L_q=-3\cos\theta\,\partial_\phi$, so $m=3$ selects $c_4$ and $m=2$ measures both.

\begin{figure}[t]
\centering
\includegraphics[width=\columnwidth]{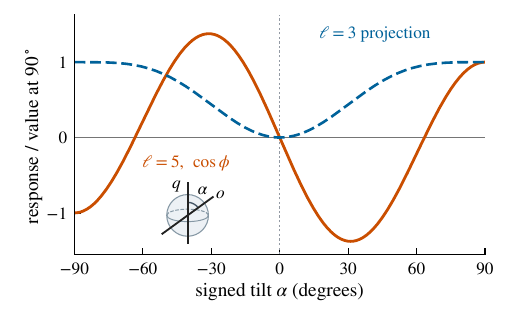}
\caption{Opposite tilts of the octupole in a fixed angular frame in Schwarzschild. The $\cos\phi$ component of $D_5$ (solid) reverses sign. The projection $\mathcal P$ (dashed) is even. At the additional zeros of the solid curve other components remain excited.}
\label{fig:tilt}
\end{figure}

Why does $B_4$ detect every misalignment? Restrict the solid harmonics $q,o$ to the complex cone $\vec n^{\,2}=0$. This removes traces and selects the highest harmonic. In a projective coordinate the restrictions $f,g$ are binary forms of degrees four and six. The condition $B_4=0$ gives~\cite{SM}
\begin{equation}
 2f g'-3 f'g=0,\qquad g^2\propto f^3 .
 \label{eq:cone}
\end{equation}
Thus $f,g$ are a square and a cube of the same quadratic up to scale. This quadratic represents a common real axis. Equation~\eqref{eq:H5} has the same zeros~\cite{SM}. Thus a single real pair cannot be misaligned solely in degree two, a possibility discussed in Ref.~\cite{Parra-Martinez:2026uul}.

The degree-two term can still dominate. Along a particular deformation of both shapes by $\epsilon$ we find $B_2\propto\epsilon$ and $B_4\propto\epsilon^2$ (Sec.~S1 of Ref.~\cite{SM}). Then $\mathcal P$ starts at $\epsilon^4$ in Schwarzschild and at $\epsilon^2$ for fixed $0<|z|<1$.

To test the coupling, prescribe the two tides independently and tilt the octupole through an angle $\alpha$,
\begin{equation}
 q=P_2(n_3),\qquad o=P_3(n_3\cos\alpha+n_1\sin\alpha).
 \label{eq:zonal}
\end{equation}
In Schwarzschild the projected octupole is
\begin{equation}
 \mathcal P=\frac{64}{3465}(1-\cos^4\alpha).
 \label{eq:angle}
\end{equation}
For small tilts this projection is quadratic, while the degree-five moment is linear. For $X_5=n_1P'_5(n_3)$ and $\alpha$ in radians,
\begin{equation}
 \left.\frac{\partial D_5}{\partial\alpha}\right|_{\alpha=0,z=0}
 =-\frac{1024}{3185325}\,X_5 .
 \label{eq:tilt5}
\end{equation}
Opposite tilts isolate this slope (Fig.~\ref{fig:tilt}). Equation~\eqref{eq:bridge} predicts the corresponding horizon slope $-304X_5/231$. For one static companion, coaxial Newtonian tides suppress both interactions at their nominal post-Newtonian orders, 13PN for the octupole and 15PN for degree five~\cite{Parra-Martinez:2026uul}.

\textit{Which horizons stay smooth?}---Allow gravitational and electric tides of all degrees with a termwise differentiable expansion in powers and logarithms of $r$. For $\mathcal Q\ne0$, the fields are smooth up to the extremal horizon if and only if all free moments share an axis.

At level three each allowed angular coupling vanishes because its value on aligned tides fixes it completely. At level four the degree-five condition tests the octupole. If the octupole passes this test, the degree-three logarithm tests the dipole $\mathcal D$ through $\Pi_3 L_{\mathcal Q}^2\mathcal D$~\cite{SM}. Even with both absent, a triaxial quadrupole forces a level-five logarithm. One combination of its coefficients gives the squared product of the eigenvalue differences, independently of higher moments.

If $\mathcal Q$ has an axis, let the first departure occur at level $c$. At that level the two inputs drive a triangular system at level $c+2$ with nonzero diagonal on every allowed $m\ne0$~\cite{SM}. With both the quadrupole and slow degree-$N$ mode excited, the polygons in Fig.~\ref{fig:polygons} first depart from the axis at level $N-1$ with $|m|=N$. Increasing the number of vertices can delay the logarithm to arbitrarily high order.

For a common axis the static equations reduce to an integrable harmonic map~\cite{Ernst:1967by,Clement:1996nh,Breitenlohner:1986um}. Factorizing the axis data~\cite{Aniceto:2019rhg,ClanceyGohberg1981} gives a series free of logarithms to every order. For analytic axis data it converges uniformly in angle and the metric and Maxwell field extend analytically across the horizon~\cite{SM}. Multicenter Majumdar-Papapetrou holes~\cite{Majumdar:1947eu,Papapetrou:1947ib} can have analytic horizons without a common axis~\cite{Hartle:1972ya}. They populate only the $c=\ell+1$ tower and have $\mathcal Q=0$.

A shell supporting the tide can carry a current while its matter stress tensor obeys the dominant energy condition~\cite{SM}. Balance fixes one combination of the electric and gravitational dipoles. Triangle symmetry eliminates the remaining vector.

\textit{Discussion}---A nonzero $D_5$ exposes a loss of smoothness without taking four derivatives at an extremal horizon. If it vanishes, a tilted dipole or a higher moment can still spoil smoothness.

Changing the dynamics can lift the common-axis cancellation. Four-derivative terms can generate an $r^3\log r$ term in an axisymmetric quadrupole without shifting either static exponent at first order~\cite{SM}. In Kerr an axisymmetric sector retains nonlinear protection~\cite{Gounis:2024hcm,BenAchour:2026lgb}. For nonaxisymmetric Kerr-Newman tides, linear absorption~\cite{Chakraborty:2026kyf} and the nonlinear source projection fix a resonant contribution to the cubic response in the radial convention of Ref.~\cite{Zhang:2026KNCubic}. In the isolated Kerr throat a cubic ringdown frequency can match an overtone with zero resonant projection~\cite{Zhang:2026viq}. Which stationary tides leave an extremal rotating horizon smooth?

\begin{acknowledgments}
The author thanks Ye Zhou for the invitation to join the work of Ref.~\cite{ZhangZhouLong}, during which the idea for this Letter arose. The author acknowledges graduate scholarship and research support through McMaster University. Research at Perimeter Institute is supported in part by the Government of Canada through the Department of Innovation, Science and Economic Development and by the Province of Ontario through the Ministry of Colleges, Universities, Research Excellence and Security.
The author directed the research and used Claude Code, Codex and Gemini to assist with derivations, computation, figures and writing. The author checked the key derivations and numerical results and takes responsibility for this work.
\end{acknowledgments}

\textit{Data availability}---The underlying calculations and data are available in Ref.~\cite{RNcode}.

\AddToHook{cmd/thebibliography/after}{\rightskip=0pt plus 1.15em\relax}
\clearpage
\section*{End Matter}

\textit{Schwarzschild matching}---The triangle in Eq.~\eqref{eq:triangle} gives two tests. Its induced octupole checks the normalization of the worldline action. Its moment of degree five predicts the logarithm on the extremal horizon.

In the worldline action $S=\int\dd\tau\,\mathcal L$, let $\mathcal L_{223\ell}$ denote the term with tidal multipoles of degrees $2,2,3,\ell$. At leading order the symmetric trace-free tensors are $E_L=-\partial_L(\log N)_{\rm app}$, where $L$ is a spatial multi-index. Set $M=1$ and remove the applied amplitudes in Eq.~\eqref{eq:inputs}, so that
\begin{equation*}
 E_{ij}n^in^j=-2q,\qquad E_{ijk}n^in^jn^k=-6o.
\end{equation*}
Let $T_L n^L=\ell!\,Y$ for a symmetric trace-free test tensor $T_L$. Matching the induced moment to the decaying field gives
\begin{equation}
 T_L\frac{\partial\mathcal L_{223\ell}}{\partial E_L}
 =-(2\ell+1)\av{Y D_\ell}\big|_{z=0} .
 \label{eq:emmatch}
\end{equation}
The derivative is evaluated on the applied pair. The factor $2\ell+1$ follows from the angular average of two harmonics of degree $\ell$ (Sec.~S4 of Ref.~\cite{SM}).

\textit{The induced octupole}---Take $\ell=3$ and $T_{ijk}=E_{ijk}$, so $Y=-o$. Since $\mathcal L_{2233}$ is quadratic in $E_{ijk}$, the left side of Eq.~\eqref{eq:emmatch} is $2\mathcal L_{2233}$. Hence $\mathcal L_{2233}=7\mathcal P/2$ in these units. At zero charge only the $B_4$ square in Eq.~\eqref{eq:squares} survives. Expanding it and restoring $M$ gives
\begin{align}
 \mathcal L_{2233}&=\frac{M^{11}}4\sum_{i=1}^{3}\kappa_i O_i,\nonumber\\[2pt]
 O_1&=E_{ij}E_{ij}E_{klm}E_{klm},\nonumber\\
 O_2&=E_{ij}E_{jk}E_{ilm}E_{klm},\nonumber\\
 O_3&=E_{ij}E_{kl}E_{ikm}E_{jlm},\nonumber\\[2pt]
 (\kappa_1,\kappa_2,\kappa_3)&=\frac{64}{1002375}(18,-35,-10).
 \label{eq:eft-love}
\end{align}
Coaxial tides probe only the combination $30\kappa_1+14\kappa_2+5\kappa_3$, which vanishes.

To compare with Appendix D of Ref.~\cite{Parra-Martinez:2026uul}, replace $O_3$ using the three-dimensional identity
\begin{equation}
 (E_{ij}E_{ijm})(E_{kl}E_{klm})=-\tfrac12 O_1+2O_2+O_3 .
 \label{eq:embasis}
\end{equation}
Including the factor $1/4$, the three coefficients in that basis are $16(13,-15,-10)/1002375$, in agreement with Ref.~\cite{Parra-Martinez:2026uul}.

\textit{One angular product, two moments}---For the triangle set $u=\cos\theta$, so $q=P_2(u)$ and $o=\sin^3\theta\cos3\phi$. The bracket $L_q=-3u\,\partial_\phi$ preserves $|m|=3$. A harmonic of degree two cannot carry this azimuthal number. Hence $B_2=0$ and $B_4=L_qo$.

Applying the bracket twice separates the two moments,
\begin{align}
 L_q B_4&=-81u^2 o=-9o+9o_5,\nonumber\\
 o_5&=(1-9u^2)o .
 \label{eq:emangle}
\end{align}
Only degrees three and five occur in $u^2o$. Since $\av{u^2o^2}=8/315=\av{o^2}/9$, the function $o_5$ is orthogonal to $o$ and has pure degree five.

At $z=0$ the first term in Eq.~\eqref{eq:emangle} gives $D_3=9c_4o$ by Eq.~\eqref{eq:D3}, with $c_4=448/22275$. To check the normalization, evaluate the three contractions in Eq.~\eqref{eq:eft-love} at $M=1$. This gives
\begin{equation*}
 \mathcal P=\frac{512}{12375},\qquad
 D_3=\frac{\mathcal P}{\av{o^2}}\,o=\frac{448}{2475}\,o ,
\end{equation*}
where $\av{o^2}=8/35$. This agrees with the radial calculation in Sec.~S3 of Ref.~\cite{SM}.

\textit{A prediction for the extremal horizon}---The independent input for $D_5$ is the $(2,2,3,5)$ row of Table~I in Ref.~\cite{Parra-Martinez:2026uul}. Vary the degree-five tide, then set it to zero. This leaves the two contractions
\begin{align}
 J_1&=E_{ac}E_{cb}T_{abijk}E_{ijk},\nonumber\\
 J_2&=E_{ab}E_{cd}T_{abcij}E_{dij} .
 \label{eq:emJ}
\end{align}
With the tabulated coefficients, Eq.~\eqref{eq:emmatch} becomes
\begin{equation}
 -11\av{YD_5}\big|_{z=0}
 =\frac{128}{1290056625}(-4J_1+5J_2).
 \label{eq:emtest}
\end{equation}
For the triangle, $q^2o$ has $|m|=3$ and is even under $\phi\mapsto-\phi$. Its only degree-five harmonic is therefore $o_5$. Taking $Y=o_5$ gives
\begin{equation*}
 (J_1,J_2)=(6912,-6912),\qquad \av{o_5^2}=\frac{128}{385}.
\end{equation*}
Dividing by the squared norm gives the coefficient of $o_5$ in $D_5$. We can now use Eq.~\eqref{eq:bridge} at $k=1$ to predict the horizon logarithm,
\begin{align}
 D_5\big|_{z=0}&=\frac{1792}{1061775}\,o_5,\nonumber\\
 \mathcal H_5&=\frac{1833975}{448}D_5\big|_{z=0}
             =\frac{76}{11}\,o_5 .
 \label{eq:empredict}
\end{align}
The horizon calculation uses the second term in Eq.~\eqref{eq:emangle} instead. Equation~\eqref{eq:H5} multiplies $9o_5$ by $76/99$ and gives the same $76/11$ in Eq.~\eqref{eq:triangle}.

\textit{Reversing the tilt}---The sign of the slope in Fig.~\ref{fig:tilt} provides a second test of the degree-five couplings. At zero tilt, Eq.~\eqref{eq:zonal} gives $\partial_\alpha o=X_3=n_1P'_3(n_3)$. Replace $o$ by $X_3$ and take $Y=X_5$. We obtain
\begin{equation*}
 (J_1,J_2)=(-48600,-29160),\quad \av{X_5^2}=15/11 .
\end{equation*}
In the fixed angular frame, Eq.~\eqref{eq:emtest} recovers the negative slope in Eq.~\eqref{eq:tilt5}.

\onecolumngrid
\clearpage
\raggedbottom
\setcounter{equation}{0}
\setcounter{figure}{0}
\setcounter{table}{0}
\setcounter{section}{0}
\setcounter{secnumdepth}{1}
\renewcommand{\theequation}{S\arabic{equation}}
\renewcommand{\thesection}{S\arabic{section}}
\renewcommand{\thetable}{S\arabic{table}}
\renewcommand{\thefigure}{S\arabic{figure}}
\renewcommand{\theHequation}{S\arabic{equation}}
\renewcommand{\theHsection}{S\arabic{section}}
\renewcommand{\theHtable}{S\arabic{table}}
\renewcommand{\theHfigure}{S\arabic{figure}}
\begin{center}
{\large\bfseries Supplemental Material for\\[3pt] Horizon Resonances Give Black Holes Cubic Love Numbers}\\[6pt]
Alan Zhang\\[2pt]
{\small\itshape Department of Physics and Astronomy, McMaster University, Hamilton, Ontario L8S 4M1, Canada\\
Perimeter Institute for Theoretical Physics, Waterloo, Ontario N2L 2Y5, Canada}
\end{center}
\setlength{\abovedisplayskip}{6.5pt plus 2pt minus 1pt}
\setlength{\belowdisplayskip}{6.5pt plus 2pt minus 1pt}
\setlength{\jot}{4pt}
\noindent
The angular identity in Sec.~\ref{sec:angle} enters both calculations. Sections~\ref{sec:seed}--\ref{sec:overlap} derive the moments and their extremal limit. The smoothness proof begins in Sec.~\ref{sec:ext}. Equation numbers without an S and all reference numbers refer to the Letter, including its End Matter.

\section{The angular test}\label{sec:angle}

We use real harmonics throughout, except when complexifying a polynomial or extracting an individual azimuthal component. Let $V_j$ be the degree-$j$ harmonics on the unit sphere. Our projections and inner product are
\begin{equation}
 \Pi_j:L^2(S^2)\to V_j,\qquad
 \av{f g}=\frac{1}{4\pi}\int_{S^2} fg\,\dd\Omega,\qquad
 \|f\|^2=\av{f^2}.
\end{equation}
We use $G=c_{\rm light}=1$ and the Lagrangian $R^{(4)}-F_{\mu\nu}F^{\mu\nu}$. To restore dimensions in the response calculation write
\begin{equation}
 K=\sqrt{M^2-Q^2}=Mk,\qquad \rho=R-M=M\varrho .
 \label{s:units}
\end{equation}

\smhead{Two projections}
The vector field $\vec n\times\nabla q$ is tangent to the sphere and has zero divergence. Thus the bracket of Eq.~\eqref{eq:bracket} obeys
\begin{equation}
 L_q o=-L_o q,\qquad
 \av{gL_q f}=-\av{fL_q g},\qquad
 L_qo=B_2+B_4 .
 \label{s:parts}
\end{equation}
The bracket $L_qo$ is an even quartic with zero mean. The derivatives can be taken on any radial extensions since the bracket kills radial gradients. It follows that the two operators
\begin{equation}
 K_j(q,o)=-\Pi_3 L_q B_j,\quad j=2,4,\qquad
 \av{oK_j(q,o)}=\|B_j\|^2
 \label{s:K}
\end{equation}
are positive semidefinite on $V_3$ at fixed $q$. The degree-five harmonic is $U_5=\Pi_5L_qB_4$ since $B_2$ cannot reach degree five.

\smhead{The common axis}
For nonzero $q\in V_2$ and $o\in V_3$ we prove the equivalence
\begin{equation}
 U_5=0\quad\Longleftrightarrow\quad B_4=0
 \quad\Longleftrightarrow\quad q,o\ \text{have a common symmetry axis}.
 \label{s:kernel}
\end{equation}
Write $q=\vec n^{\,\mathsf T}S\vec n$ with $S$ real symmetric and trace free. If $S$ has a repeated eigenvalue, rotate and rescale so that $q=P_2(\cos\theta)$. On an azimuthal mode $m$, $L_q=-3i m\cos\theta$. Multiplication by $\cos\theta$ has a nonzero raising coefficient at every allowed $m$. Hence the maps to degrees four and five both kill precisely $m=0$.

For distinct eigenvalues we show that $U_5=0$ would force $o=0$. Extend each harmonic to a solid harmonic and evaluate it on the complex null cone using
\begin{equation}
 \boldsymbol\xi(t)=\left(\frac{1-t^2}{2},\,\frac{i(1+t^2)}{2},\,t\right),
 \qquad \boldsymbol\xi\cdot\boldsymbol\xi=0,\qquad
 \boldsymbol\xi\times\boldsymbol\xi'=i\boldsymbol\xi .
 \label{s:cone}
\end{equation}
Restriction kills every factor of $\vec n^{\,2}$. It retains exactly the highest harmonic and is injective on that harmonic, by the unique decomposition into traceless and trace terms. If $f$ and $g$ are restrictions of forms of degrees $l$ and $j$, Euler's identity gives
\begin{equation}
 i\left.(L_{f_{\rm sol}}g_{\rm sol})\right|_{\boldsymbol\xi}
   = l f g'-j f'g ,
 \label{s:wronskian}
\end{equation}
where the subscript denotes the solid harmonics. For a quadrupole and octupole this proves Eq.~\eqref{eq:cone} when $B_4=0$. Any quadratic in $t$ is $\mathbf a\cdot\boldsymbol\xi$ for a unique complex vector $\mathbf a$. Its square represents the traceless part of $\mathbf a\mathbf a^{\mathsf T}$. Reality then makes the axis real up to an overall phase. Proportional traceless dyads of $\mathbf a$ and $\bar{\mathbf a}$ differ before trace removal by a multiple of the identity. Their difference has rank at most two, so the multiple vanishes.

Choose the pole of the coordinate $t$ away from the zeros of $f=q(\boldsymbol\xi)$. This quartic has four simple roots. At a multiple root $S\boldsymbol\xi$ would be orthogonal to both $\boldsymbol\xi$ and $\boldsymbol\xi'$, hence parallel to $\boldsymbol\xi$. A real symmetric matrix with distinct eigenvalues has no complex null eigenvector. Put $g=o(\boldsymbol\xi)$ and $b=B_4(\boldsymbol\xi)$. If $U_5=0$, Eq.~\eqref{s:wronskian} gives
\begin{equation}
 2fb'-4f'b=0,\qquad b=C f^2,\qquad
 2fg'-3f'g=iC f^2 .
\end{equation}
At every root of $f$ the last equation forces $g=0$. Write $g=fh$, where $\deg h\le2$. Substitution gives $2fh'-f'h=iC f$. Thus $h$ must vanish at the same four roots. No step in this proof of Eq.~\eqref{s:kernel} divides by an eigenvalue difference.

\smhead{Tilting two zonal harmonics}
Let $\mu=\cos\alpha$ in Eq.~\eqref{eq:zonal}. For $q=P_2(\cos\theta)$ the quantities $\|B_j\|^2/\|o\|^2$ on a single real azimuth $m$ follow by raising and lowering once with $\cos\theta$,
\begin{equation}
 W_{2m}=9m^2\,\frac{9-m^2}{35},\qquad W_{4m}=9m^2\,\frac{16-m^2}{63}.
 \label{s:eigen}
\end{equation}
Tilting the octupole in the $n_1,n_3$ plane first adds $\alpha\, n_1 P_3'(n_3)$, a pure $|m|=1$ harmonic. Both weights in Eq.~\eqref{s:eigen} are positive there. Thus $D_3$ begins at first order in $\alpha$, whereas $\av{oD_3}$ begins at second order.

A tilted $P_3$ has norm squared $1/7$. By the addition theorem the fraction of that norm with azimuths $\pm m$, $m>0$, is $2(3-m)![P_3^m(\mu)]^2/(3+m)!$, with $P_3^m$ the associated Legendre function. Summation gives
\begin{align}
 \|B_2\|^2&=\frac{27}{245}(1-\mu^2)(1+15\mu^2),&
 \|B_4\|^2&=\frac{45}{49}(1-\mu^2)(1+\mu^2).
 \label{s:tilt}
\end{align}
Equation~\eqref{eq:squares} yields Eq.~\eqref{eq:angle} and the full dependence on charge. In units of $\mathcal P_\perp=64/3465$,
\begin{equation}
 \frac{\mathcal P}{\mathcal P_\perp}=
 \frac{k^7(1-\mu^2)}{9800}
 \left[9800+5843z^2+692z^4+(9800+10595z^2+1880z^4)\mu^2\right].
 \label{s:angcurve}
\end{equation}
Figure~\ref{fig:shapes}(a) uses this fixed normalization. At fixed $|z|<1$, the angle of maximum response follows by differentiating with respect to $\mu^2$,
\begin{equation}
 \cos^2\alpha_{\max}
 =\frac{594z^2(4+z^2)}{9800+10595z^2+1880z^4}.
 \label{s:peak}
\end{equation}
The maximum is at right angles only for Schwarzschild. It moves to $79.33^\circ$ for $z=0.4$ and $74.00^\circ$ for $z=0.65$. As $|z|\to1$, $\cos^2\alpha_{\max}\to2/15$ while the entire curve tends to zero. Varying $\alpha$ compares separately prescribed static fields.

\smhead{Reversing the tilt}
For a signed tilt in the $n_1,n_3$ plane define $X_j=n_1 P_j'(n_3)$. Write $[f]_{j1}=\av{X_j f}/\av{X_j^2}$ for the real cosine component in this basis. The addition theorem gives
\begin{equation}
 [o]_{31}=\tfrac14\sin\alpha\,(5\cos^2\alpha-1),\qquad
 \av{X_3^2}=\tfrac67,\qquad \av{X_5^2}=\tfrac{15}{11}.
 \label{s:oriented}
\end{equation}
The operator $L_q=-3n_3\partial_\phi$ preserves $m$. Since the leading coefficients of $P_3'$ and $P_5'$ have ratio $4/21$, $\Pi_5(n_3^2 X_3)=4X_5/21$. Equation~\eqref{eq:H5} therefore gives
\begin{equation}
 [\mathcal H_5]_{51}=-\frac{304}{231}[o]_{31},
 \qquad
 [D_5]_{51}\big|_{z=0}=\frac{448}{1833975}[\mathcal H_5]_{51}.
 \label{s:slope5}
\end{equation}
Only this component enters at first order in $\alpha$, giving Eq.~\eqref{eq:tilt5}. Subtracting $D_5(-\alpha)$ from $D_5(\alpha)$ and dividing by $2\alpha$ measures this slope with an error of order $\alpha^2$. The two curves in Fig.~\ref{fig:tilt} are $1-\cos^4\alpha$ and $\sin\alpha\,(1-5\cos^2\alpha)$. The second curve vanishes also at $\cos^2\alpha=1/5$, where the input has no $|m|=1$ component. Other components of $\mathcal H_5$ survive at that angle.

\smhead{Approaching the missing degree-two channel}
Equation~\eqref{s:kernel} excludes $B_4=0$ with $B_2\ne0$ for one pair of real harmonics. This distinction matters for interpreting the zero of the degree-two coefficient in the Schwarzschild action~\cite{Parra-Martinez:2026uul}. How small can $B_4$ be relative to $B_2$? Set $(x,y,u)=(n_1,n_2,n_3)$ and vary both shapes, holding the field amplitudes $A,B$ fixed,
\begin{equation}
 q=P_2(u)+\tfrac12\epsilon(x^2-y^2),\qquad
 o=P_3(u)+b\epsilon u(x^2-y^2).
 \label{s:shape}
\end{equation}
Direct differentiation gives
\begin{equation}
 L_qo=3\epsilon xy+(12b-15)\epsilon xyu^2-2b\epsilon^2xy(x^2-y^2).
\end{equation}
At $b=5/4$ the middle term vanishes. The two terms left are harmonic and have different degrees. Their norms follow by integrating the monomials,
\begin{align}
 B_2&=3\epsilon xy,& \|B_2\|^2&=\tfrac35\epsilon^2,\nonumber\\
 B_4&=-\tfrac52\epsilon^2xy(x^2-y^2),&\|B_4\|^2&=\tfrac5{63}\epsilon^4.
 \label{s:suppression}
\end{align}
Thus $\|B_4\|^2/\|B_2\|^2=25\epsilon^2/189$ for $\epsilon\ne0$. The ratio can approach zero even though it never vanishes for a misaligned pair. Substitution in Eqs.~\eqref{eq:D3} and \eqref{eq:squares} gives
\begin{align}
 \frac{D_3}{k^7}&=\frac65 c_2\epsilon^2 P_3(u)
 +\left(9 c_2\epsilon+\frac53 c_4\epsilon^3\right)u(x^2-y^2),\nonumber\\
 \frac{\mathcal P}{k^7}&=\frac35 c_2\epsilon^2+\frac5{63}c_4\epsilon^4 .
 \label{s:crossover}
\end{align}
At $z=0$ this is $\mathcal P=64\epsilon^4/40095$. For fixed $0<|z|<1$ the leading power is two. The two terms are equal at $\epsilon^2=189c_2/(25c_4)$. Normalizing each input to unit norm leaves both leading powers unchanged, since the norms are smooth and nonzero at $\epsilon=0$.

\begin{smfigure}
\begin{minipage}{.485\linewidth}
\centering
\includegraphics[width=\linewidth]{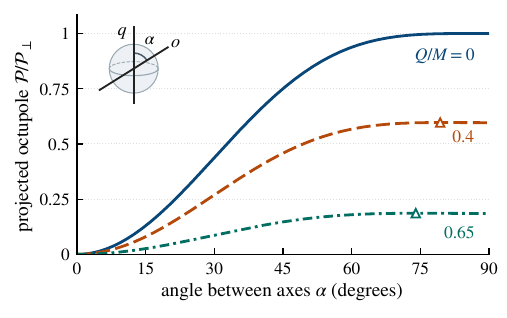}
\par\small (a) Relative orientation
\end{minipage}\hfill
\begin{minipage}{.485\linewidth}
\centering
\includegraphics[width=\linewidth]{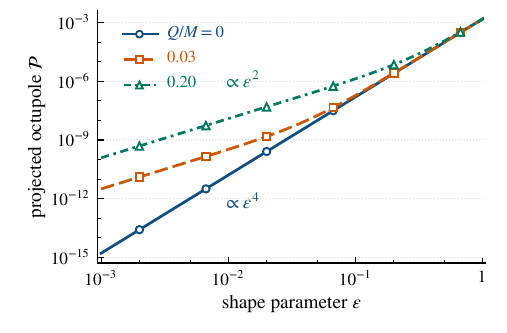}
\par\small (b) Correlated change of shape
\end{minipage}
\caption{The same projected moment $\mathcal P$ for two ways of departing from a common axis. (a) Tilting two axial harmonics gives a quadratic onset at every subextremal charge. Triangles on the charged curves mark the shallow maxima of Eq.~\eqref{s:peak}. (b) For the shapes~\eqref{s:shape} with $b=5/4$, the neutral curve starts at fourth order in $\epsilon$. The lines are Eq.~\eqref{s:crossover}. Symbols show the projected solutions of the radial field equations.}
\label{fig:shapes}
\end{smfigure}

\section{The radial boundary condition and the induced moment}\label{sec:seed}

\smhead{Applied fields}
With $t_{\rm K}$ the static Killing time, write
\begin{equation}
 \dd s_4^2=-N^2\dd t_{\rm K}^2+N^{-2}\dd\bar s^2,\qquad
 A_{\rm em}=\Phi\,\dd t_{\rm K}.
\end{equation}
For a subextremal background the quotient metric and potentials are
\begin{equation}
 \dd\bar s^2=\dd\rho^2+(\rho^2-K^2)\dd\Omega^2,\qquad
 N_0=\frac{\sqrt{\rho^2-K^2}}{\rho+M},\qquad \Phi_0=-\frac{Q}{\rho+M}.
 \label{s:background}
\end{equation}
We shift $\Phi$ by a constant to set its horizon value to zero when needed. We use the electric sector after a constant duality rotation, assuming that the Maxwell field inherits the static symmetry. For each harmonic $Y_\ell$ denote the growing terms of $\delta N$ and $\delta\Phi$ by $(G_\ell,E_\ell)\rho^\ell Y_\ell$. This expansion applies where the background is weak, the sources are still external and the applied tide remains small. In Eq.~\eqref{eq:inputs}, $M^2G_2=A$, $M^3G_3=B$ and $E_2=E_3=0$. A tide generated by distant matter can be held static by stresses. The result does not assume a freely orbiting binary.

\smhead{Reduction to a Schwarzschild seed}
The static target metric is proportional to $\dd u\,\dd w/(u-w)^2$ for $u=\Phi+N$ and $w=\Phi-N$. Its isometry
\begin{equation}
 f_v(y)=\frac{y-v}{1-vy},\qquad v=\frac{Q}{M+K},\qquad
 (u,w)=\big(f_v(u_s),f_v(w_s)\big)
 \label{s:charge}
\end{equation}
leaves the quotient metric fixed~\cite{Harrison:1968wue}. Substitution of $u_s=-w_s=\sqrt{(\rho-K)/(\rho+K)}$ gives Eq.~\eqref{s:background}. The derivative at $u_s=1,w_s=-1$ acts on the leading growing and independent decaying coefficients by the matrix
\begin{equation}
 \mathsf C=K^{-1}\begin{pmatrix}M&Q\\Q&M\end{pmatrix}.
\end{equation}
Inverting this matrix and changing to $t=\rho/K$ gives the dimensionless seed amplitudes
\begin{equation}
 g_\ell=K^{\ell-1}(MG_\ell-QE_\ell),\qquad
 e_\ell=K^{\ell-1}(ME_\ell-QG_\ell).
 \label{s:seed}
\end{equation}
A balanced dipole has $MG_1=QE_1$ and hence $g_1=0$. At higher orders we keep the driven dipole and fix the frame by the mass center. We hold the independent growing moments fixed, specifying their finite parts at a common matching scale when a logarithm occurs.

\smhead{Regular basis}
Use coordinates $\sigma,\chi$ on the target and a round conformal metric on the angular sections. Write $d=t^2-1$ and
\begin{align*}
 N_s&=e^\sigma\sec\chi,&\Phi_s&=e^\sigma\tan\chi,&
 \sigma&=\tfrac12\log[(t-1)/(t+1)]+U,&\chi&=\sqrt d\,W.
\end{align*}
\begin{equation}
 K^{-2}\dd\bar s^2=e^{2a}\dd t^2+d\,e^{2b}\Omega_{AB}
 (\dd x^A+V^A\dd t)(\dd x^B+V^B\dd t),\label{s:fermi}
\end{equation}
with $D_A V^A=0$ and $D_A$ the unit-sphere derivative. A linear gravitational mode has $U=\delta\log N_s$ and an electric one has $(t-1)W=\delta\Phi_s$. Normalize the two solutions by
\begin{equation}
 p_\ell=2^{-\ell}\binom{2\ell}{\ell},\qquad
 C_{\ell j}=\frac{\ell!}{(\ell-j)!}\,p_\ell,\qquad
 Y_\ell^G=\frac{(dP_\ell'',-2P_\ell',0,0)}{C_{\ell2}},\qquad
 Y_\ell^E=\frac{(0,0,0,P_\ell')}{C_{\ell1}} .
 \label{s:profiles}
\end{equation}
Entries are ordered as $(U,b,a,W)$. Primes denote $t$ derivatives. The radial index $j=2,1$ distinguishes gravity and electricity and is unrelated to azimuth.

\smhead{Cubic resonance}
The radial equations through second order admit polynomial particular solutions in these variables (Sec.~\ref{sec:coeffs}). A cubic source can have a projection onto a homogeneous mode. If $\mathsf L_\ell Y_\ell=0$, differentiation in the degree gives
\begin{equation}
 \mathsf L_\ell\left.\partial_\nu Y_\nu\right|_\ell
   =-\left.(\partial_\nu\mathsf L_\nu)\right|_\ell Y_\ell .
 \label{s:degree}
\end{equation}
The left-hand solution is regular at $t=1$. Equation~\eqref{eq:radial} differentiates the normalization as well. Holding $C_{\ell j}$ fixed would add only a homogeneous polynomial. For either choice let $L_\ell^G,L_\ell^E$ be the two coefficients of the degree derivatives. They multiply unit $t^\ell\log t$ in the seed potentials.

To extract the second branch, use the real large-$|t|$ expansion with $\log|t|$ on the two sides. In $\partial_\nu P_\nu|_\ell$ the part of parity opposite to $P_\ell$ is the Legendre function $Q_\ell(t)$ of the second kind. At $\ell=0$ this follows by splitting $\log[(t+1)/2]$ into its even and odd parts. Differentiating the three-term recurrence gives the result at successive degrees, since the inhomogeneous polynomial has the growing parity. With $Q_\ell(t)\sim t^{-\ell-1}/[(2\ell+1)p_\ell]$, Eq.~\eqref{s:profiles} gives the decaying amplitudes
\begin{equation}
 d_G=R_{\ell2}L_\ell^G,\qquad d_E=R_{\ell1}L_\ell^E,\qquad
 R_{\ell j}=\frac{(-1)^j(\ell+j)!(\ell-j)!}{(\ell!)^2(2\ell+1)p_\ell^2}.
 \label{s:R}
\end{equation}
In $W$ the decaying power is $t^{-\ell-2}$ before multiplication by $t-1$. For gravity this conversion also follows from the interior integral of Ref.~\cite{Parra-Martinez:2026uul}. For example, the complete radial function in Fig.~\ref{fig:regularity} is
\begin{equation}
 W_3(t)=t(t^2-1)\log(t+1)-
 \frac{(t-1)(15t^2+24t+8)}{15(t+1)} .
 \label{s:W3}
\end{equation}
Subtracting $d Q_3''(t)/15$ from $W_3$ removes the $8t^{-4}/105$ tail and leaves a pole $-1/[15(t-1)]$. The outer horizon condition fixes its cancellation. No condition on an inner horizon has been imposed.

\smhead{Identifying the branches}
We use a minimal exterior subtraction, analytic in $M,Q$ at fixed matching scale. The far field generated locally by iterating the growing solution then has even parity under the formal continuation $K\to-K$ at fixed nonzero $Q$ and fixed $\rho$. Keep the matching scale fixed and use $\log|\rho/K|$. In the seed the parity operation takes $(\sigma,\chi)$ to $(-\sigma,-\chi)$ on this branch. It inverts both $u_s,w_s$ and sends $v$ to $1/v$, leaving the physical potentials unchanged. The regular first-order modes and the polynomial second-order solution obey this parity. The first odd part, half the difference of the two continuations, therefore satisfies the homogeneous linearized field equations. This prescription isolates the independent decaying branch by formal continuation of one physical solution. At $Q=0$ the corresponding separation uses radial parity for the positive-mass solution with the lower fields in the same covariant gauge~\cite{Bucciotti:2026ydb,Parra-Martinez:2026uul}. A Love coefficient proportional to $|M|^{11}$ on signed continuation is compatible with the mass symmetry~\cite{Parra-Martinez:2025bcu}.

First identify the lower-order fields in the two expansions. A radial displacement can still change a raw tail. To remove it, decompose the odd metric perturbation at $\ell\ge2$ as
\begin{equation}
 (\delta\bar g_{AB})^{\tf}=(\rho^2-K^2)h_T(D_AD_BY_\ell)^{\tf},
 \qquad \delta\bar g_{\rho A}^{\rm polar}=j_\rho D_A Y_\ell .
\end{equation}
A pullback by $(X Y_\ell,Z D^A Y_\ell)$ adds $2Z$ to $h_T$ and $X+(\rho^2-K^2)Z'$ to $j_\rho$, with primes here denoting $\partial_\rho$. Consequently the gauge-invariant pair is
\begin{equation}
 \binom{\delta N}{\delta\Phi}_{\rm odd}
 -\left[j_\rho-\tfrac12(\rho^2-K^2)h_T'\right]\binom{N_0'}{\Phi_0'} .
 \label{s:gauge}
\end{equation}
The correction vanishes in the gauge of Eq.~\eqref{s:fermi}. For example, the coefficient of $t^{-4}$ in the raw seed field $\sqrt{(t-1)/(t+1)}\,W_3(t)$ is $(59+35\log t)/560$. Only the independent branch has coefficient $8/105$. Applying $\mathsf C$ and restoring the factor $K^{\ell+1}$ in the decaying power gives the dimensional moments
\begin{equation}
 \binom{\delta N}{\delta\Phi}_{\rm resp,\ell}
 \supset\frac{1}{\rho^{\ell+1}}\binom{\mathcal N_\ell}{\mathcal E_\ell},
 \qquad
 \binom{\mathcal N_\ell}{\mathcal E_\ell}
 = K^\ell\begin{pmatrix}M&Q\\Q&M\end{pmatrix}\binom{d_G}{d_E}.
 \label{s:boost}
\end{equation}
For the dipole the invariant and the mass-frame moment are
\begin{equation}
 \delta\Phi-\frac{\Phi_0'}{N_0'}\delta N,\qquad \mathcal E_1=K^3d_E/M .
\end{equation} These definitions hold in the tidal region. They do not identify a multipole of the entire spacetime beyond the material sources.

\section{Computing the cubic coefficients}\label{sec:coeffs}

We solve for the second-order polynomials and project the cubic source onto the regular modes. The direct third-order solution is available in Ref.~\cite{RNcode}. For the interior projection in vacuum see Ref.~\cite{Parra-Martinez:2026uul}.

\smhead{Projection of the field equations}
In the gauge of Eq.~\eqref{s:fermi} define
\begin{equation}
 \dot f=\partial_t f-V^A D_A f,\qquad S_{AB}=D_{(A}V_{B)},\qquad C=\cos^2\chi .
\end{equation}
The target metric is $C\,\dd\sigma^2-\dd\chi^2$. The curvature of the angular sections and their extrinsic curvature give the density per $\dd t\,\dd\Omega$, up to an overall factor,
\begin{align}
 \mathscr L={}&e^a(1-\Delta_\Omega b-C|DU|^2+|D\chi|^2)-(t e^{2b})'
 \nonumber\\
 &+d\,e^{2b-a}\left[\left(\frac{t}{d}+\dot b\right)^2
 -\frac12 S_{AB}S^{AB}-C\left(\frac1d+\dot U\right)^2+\dot\chi^2\right].
 \label{s:action}
\end{align}
The endpoint term fixes the convention for the polynomial integral below. At degree $j$ put $J=j(j+1)$. The linear operator on $(U,b,a,W)$ is
\begin{equation}
 \mathsf L_j Y=\begin{pmatrix}
 2[(dU')'-JU+2b'-a']\\
 -2(db')'-4U'+Ja+2ta'\\
 (J-2)b-2tb'+2U'+2a\\
 -2d[dW''+4tW'+(2-J)W]
 \end{pmatrix}.
 \label{s:linear}
\end{equation}
The longitudinal momentum and traceless angular equations follow by taking the divergences in the contracted Bianchi identity. The only transverse traceless two-tensor on a regular two-sphere is zero. One must still vary the divergence-free shift.

For a pair of inputs of degrees summing to $n$, take powers descending by two from the degrees
\begin{equation}
 \begin{array}{c|cccc}
  &U&b&a&W\\ \hline
  \text{maximum degree}& n-1&n&n&n-2
 \end{array}
 \qquad U,a\ \text{divisible by }d .
 \label{s:ansatz}
\end{equation}
This follows by matching the top powers in Eq.~\eqref{s:linear} and the parity of the quadratic sources. For the inputs used here the ansatz can also be verified by substitution at every power, including the radial constraints. The polynomial branch has no independent decaying part. The metric frame, charges and independent growing data fix residual homogeneous freedom. Angular products are ordinary harmonic projections with the useful reduction
\begin{equation}
 \Pi_j(DY_l\cdot DY_{l'})=
 \tfrac12[l(l+1)+l'(l'+1)-J]\,\Pi_j(Y_lY_{l'}).
\end{equation}

Expand Eq.~\eqref{s:action} to fourth order in the fields, setting $\chi=\sqrt d\,W$ before expanding. Take the spherical mean and integrate the radial polynomials from $-1$ to $1$. This is Legendre projection by polynomial continuation. Odd powers integrate to zero and $t^{2p}$ integrates to $2/(2p+1)$. For each scalar projection let $\mathsf H$ be the integrated quadratic Hessian on the basis~\eqref{s:ansatz} and $s$ the cubic variation against that basis with two linear inputs. The second-order coefficient vector and its contribution to the stationary quartic are
\begin{equation}
 f=-\mathsf H^{-1}s,\qquad
 \mathscr V_{\rm scalar}=-\tfrac12 s^{\mathsf T}\mathsf H^{-1}s .
\end{equation}
Take the inverse on a nonsingular minor after removing null directions, and test the resulting polynomial in Eq.~\eqref{s:linear} with its source. With unit mean square for the stream harmonic and $V=\vec n\times D\pi$, the shift term in the radial density reduces to
\begin{equation}
 c\pi-\tfrac14 dJ(J-2)\pi^2
 \quad\longrightarrow\quad \frac{c^2}{dJ(J-2)},\qquad j\ge2,
\end{equation}
where $c$ is the projected linear term in the stream. The $j=1$ Killing shift has no source. Add the integrated shift term, the scalar contributions and the direct quartic on the linear fields.

Differentiate this quartic with respect to the amplitude of a growing test mode of type $G$ or $E$ and degree $\ell$, divide by the mean square of the test harmonic, and denote the cubic coefficients by $\mathscr V_G,\mathscr V_E$. We extract coefficients in a power series, so a derivative with respect to $p$ identical inputs is divided by $p!$. Projection onto the regular mode in Eq.~\eqref{s:degree} gives
\begin{equation}
 \int_{-1}^1 \frac{d^j(P_\ell^{(j)})^2}{C_{\ell j}^2}\,\dd t=2R_{\ell j},
 \qquad d_G=-\frac{\mathscr V_G}{4(2\ell+1)},\qquad
 d_E=\frac{\mathscr V_E}{4(2\ell+1)} .
 \label{s:project}
\end{equation}
The right side of Eq.~\eqref{s:degree} is $(2\ell+1)(2U,0,-b,-2dW)^{\mathsf T}$ on a regular mode. Its pairing with the gravitational or electric test is $4(2\ell+1)R_{\ell2}$ or $-4(2\ell+1)R_{\ell1}$, respectively. The source is minus the corresponding variation of the quartic. The sign of the electric norm integral is negative because $d<0$ on the integration interval.

\smhead{A small set of angular projections}
Take the seed quadrupoles to be $g_2 q,e_2 q$ and the octupoles $g_3 o,e_3 o$. Set $x=e_2/g_2,\ y=e_3/g_3$ and divide the outputs by $g_2^2g_3$. All formulas below are polynomial after restoring that factor. The needed linear profiles in Eq.~\eqref{s:profiles}, omitting zero entries, are
\begin{equation}
 (U_2,b_2)=(d,-2t),\qquad (U_3,b_3)=(td,\tfrac15-t^2),
 \qquad W_2=t,\qquad W_3^E=t^2-\tfrac15 .
\end{equation}
For $q=P_2(\cos\theta)$ take $o$ in turn of azimuthal order $m=0,2,3$. Projecting onto $o$ with Eq.~\eqref{s:project} gives Table~\ref{tab:seeds}. In the last row the degree-three gravitational term at $x=y=0$ is $448/2475$. Division by $R_{32}=8/105$ recovers the unit-amplitude logarithm $392/165$.

\begin{smtable}
\caption{Seed octupole amplitudes in units of $g_2^2g_3$. The last two columns are the eigenvalues of $K_j(q,\cdot)$ from Eq.~\eqref{s:eigen}.}
\label{tab:seeds}
\renewcommand{\arraystretch}{1.65}
\begin{tabular*}{.94\linewidth}{@{\extracolsep{\fill}}ccccc}
\hline\hline
$m$ & $d_G/(g_2^2g_3)$ & $d_E/(g_2^2g_3)$ & $W_{2m}$ & $W_{4m}$\\\hline
0 & 0 & 0 & 0 & 0\\
2 & $\dfrac{128(392+81x^2+55xy)}{363825}$ & $-\dfrac{64(110x+228y+91x^2y)}{363825}$ & $36/7$ & $48/7$\\[3pt]
3 & $\dfrac{8(2744+717x^2-260xy)}{121275}$ & $-\dfrac{16(-130x+672y+85x^2y)}{121275}$ & $0$ & $9$\\[3pt]
\hline\hline
\end{tabular*}
\end{smtable}

Why do these rows suffice? The two identical quadrupoles give $\mathrm{Sym}^2 V_2=V_0\oplus V_2\oplus V_4$. Coupling to $V_3$ allows three maps to $V_3$ and two to $V_5$. For $m=0$, projection onto both $P_3$ and $P_5$ gives zero for each monomial in $x,y$. This also follows from the direct common-axis calculation in Ref.~\cite{RNcode}. The zero removes one coefficient for each target. For degree three, the last two columns of Table~\ref{tab:seeds} are independent. For degree five, the map $U_5$ is nonzero on the $m=3$ test and spans the remaining space. This argument applies to arbitrary real $q,o$ when the electric and gravitational inputs at each degree share a shape. It includes purely gravitational tides. Independent electric and mass quadrupoles require a separate calculation.

For degree five one can use $o=\sin^3\theta\cos3\phi$ and the test $o_5=(1-9\cos^2\theta)o$. Then $U_5=9o_5$. Equation~\eqref{s:project} gives, for the same seed inputs,
\begin{equation}
 \frac{1}{g_2^2g_3}\binom{d_G}{d_E}_{\!5}=
 \frac{16}{468242775}
 \binom{7(784-303x^2+260xy)}{4(143x-1020y+136x^2y)}U_5 .
 \label{s:seed5}
\end{equation}
For $E_2=E_3=0$, Eq.~\eqref{s:seed} gives $x=y=-z$ and $g_2^2 g_3=K^4M^3G_2^2G_3$. Apply Eq.~\eqref{s:boost} and solve the two rows of Table~\ref{tab:seeds} for the coefficients of $K_2,K_4$. Write $D_\ell^\Phi$ for the electric partner of $D_\ell$. The result in the dimensionless units of the Letter is
\begin{align}
 \binom{D_3}{D_3^\Phi}&=k^7
 \begin{pmatrix}
 c_2&c_4\\[2pt]
 16z(2+13z^2)/33075&8z(116+19z^2)/33075
 \end{pmatrix}
 \binom{K_2(q,o)}{K_4(q,o)}, \label{s:D3}\\
 \binom{D_5}{D_5^\Phi}&=\frac{16 k^9}{468242775}
 \binom{5488+3207z^2-544z^4}{13z(692-65z^2)}U_5 .
 \label{s:D5}
\end{align}
In Eq.~\eqref{s:seed5} the first line supplies $7(784-43z^2)$ and the second supplies $4z^2(877-136z^2)$ after the boost into the lapse. Their sum is $8151-2119k^2-544k^4$, the numerator of the factor in parentheses in Eq.~\eqref{eq:bridge}. The End Matter compares the zero-charge limit of Eq.~\eqref{s:D5} and the mixed octupole with the independent Schwarzschild calculation of Ref.~\cite{Parra-Martinez:2026uul}.

The $c_j$ are given in Eq.~\eqref{eq:squares}. Charge conjugation reverses the electric moments. For the triangle, $K_2=0$ and $K_4=9o$. In Fig.~\ref{fig:charge} we divide the coefficient of $o$ or $o_5$ in each row by that of the lapse in the same degree at $z=0$. Only the mixed monomial is shown. In particular, the pure octupole is not part of this normalization.

Together the two degree-three moments determine the two angular structures whenever $0<|z|<1$. Divide out $k^7$ and multiply the first row in Eq.~\eqref{s:D3} by $1091475/8$, the second by $33075/(8z)$. With $s=z^2$ the determinant is
\begin{equation}
 -14(1-s)(784-242s-47s^2).
 \label{s:det}
\end{equation}
This inversion becomes ill-conditioned near either endpoint in the original variables.

\section{Worldline coefficients and the role of the applied field}\label{sec:worldline}

\smhead{Mass multipoles}
In this section the harmonics $\widehat q=G_2 q$ and $\widehat o=G_3 o$ include the dimensional amplitudes. Define the symmetric trace-free (STF) tidal tensors by $E_L=-\partial_L U_{\rm app}$ at leading weak-field order, where $U_{\rm app}$ is the applied part of $\log N$, with $L$ a spatial multi-index. Here $E_L$ is gravitational, distinct from the electric amplitudes $E_\ell$. In the normalization of Ref.~\cite{Bucciotti:2026ydb},
\begin{align}
 \widehat q&=-\tfrac12 E_{ab}n^a n^b,&
 \widehat o&=-\tfrac16 E_{abc}n^a n^b n^c .
\end{align}
A worldline term $\int\dd\tau\,\mathcal L$ induces $I_L=\ell!\,\partial\mathcal L/\partial E_L$. Its field and the matching against an arbitrary STF test $T_L$ are
\begin{align}
 \delta(\log N)_{\rm resp}&\supset
 -\frac{(2\ell-1)!!}{\ell!}\frac{I_L n^L}{\rho^{\ell+1}},
 &
 T_L\frac{\partial\mathcal L}{\partial E_L}
 &=-\frac{2\ell+1}{\ell!}\, \av{\mathcal N_\ell\, T_L n^L} .
 \label{s:matching}
\end{align}
The second relation follows from $\av{(I_L n^L)(T_J n^J)}=\ell!\,I_LT_L/(2\ell+1)!!$ for two STF tensors of rank $\ell$. The leading independent coefficient is the same for the lapse and its logarithm. Taking $T_L n^L=\ell!\,Y$ and removing the applied amplitudes at $M=1$, $Q=0$ gives Eq.~\eqref{eq:emmatch} of the End Matter.

\smhead{Mixed sector}
Write $X_{ac}$ and $X_{iabc}$ for the STF parts in the displayed free indices of
\begin{equation}
 \epsilon_{ajk}E_{jb} E_{kbc},\qquad
 \epsilon_{ijk}E_{ja} E_{kbc},
\end{equation}
respectively. The trace decomposition of $L_{\widehat q}\widehat o$ gives $X_{ac}n^an^c/7$ and $X_{iabc}n^in^an^bn^c/2$. Their squared norms are $2X_{ac}X_{ac}/735$ and $2X_{iabc}X_{iabc}/315$. The quartic interaction is homogeneous of degree two in the octupole. Setting $T_{ijk}=E_{ijk}$ in Eq.~\eqref{s:matching} yields
\begin{equation}
 \mathcal L_{2233}=\frac72\av{\widehat o\,\mathcal N_3^{(223)}}
 =M^4K^7\left(\frac{c_2}{105}X_{ac}X_{ac}
                +\frac{c_4}{45}X_{iabc}X_{iabc}\right).
 \label{s:STF}
\end{equation}
The superscript specifies the three inputs. Varying the quadrupole instead gives the reciprocal moment
\begin{equation}
 \mathcal N_2^{(233)}
 =-\frac75 M^4K^7\Pi_2 L_{\widehat o}(c_2\Pi_2+c_4\Pi_4)L_{\widehat o}\widehat q .
\end{equation}
For the normalized shapes in Fig.~\ref{fig:charge}, $\av{o^2}=8/35$ and $\av{q^2}=1/5$. Thus, after removing the applied amplitudes, the quadrupole coefficient is $8/5$ times the octupole coefficient.

For $Q=0$, $c_2=0$ and $c_4=448/22275$. Contracting the two Levi-Civita tensors after trace removal gives, in the basis of Eq.~\eqref{eq:eft-love},
\begin{equation}
 28 X_{iabc}X_{iabc}=18O_1-35O_2-10O_3 .
 \label{s:operatornorm}
\end{equation}
With $K=M$, Eq.~\eqref{s:STF} then gives the normalization in the End Matter.

\smhead{Pure octupole and the Schwarzschild limit}
For a purely gravitational tide at $Q=0$, put $H_j=\Pi_j(q^2)$. The odd-degree logarithms from the quadrupole and octupole are
\begin{align}
 L^G_3&=g_3^3\Pi_3\!\left[o\left(\tfrac{3136}{2145}\Pi_0(o^2)-\tfrac{588}{143}\Pi_2(o^2)\right)\right]
 +g_2^2g_3\Pi_3\!\left[o\left(\tfrac{224}{33}H_0-\tfrac{140}{11}H_2-\tfrac{112}{27}H_4\right)\right],\nonumber\\
 L^G_5&=\tfrac{1568}{1235}g_2^2g_3\,\lambda_5[q,o],\qquad
 \lambda_5[q,o]=\tfrac{19}{396}U_5 .
 \label{s:schw}
\end{align}
A complex test isolates the azimuth-three output of a pure octupole,
\begin{equation}
 o=\sin\theta(5\cos^2\theta-1)e^{i\phi},\qquad
 [g_3^3]L^G_3=\frac{1792}{1287}\sin^3\theta\,e^{3i\phi}.
\end{equation}
The prefactor is $4(448/1287)$ in the convention of Ref.~\cite{Bucciotti:2026ydb}. The aligned zero and this test fix the two pure octupolar couplings. Equation~\eqref{s:matching} gives
\begin{equation}
 \mathcal L_{3333}=\frac{M^{13}}{24}
 \left[-\frac{16}{2413125}(E_{ijk}E_{ijk})^2
       +\frac{32}{289575}E_{ijk}E_{ilm}E_{jln}E_{kmn}\right].
\end{equation}
For $q=P_2(n_3)$ and $o=\sin^3\theta\cos3\phi$ the coefficients of $g_2^2g_3$ in Eq.~\eqref{s:schw} are $392o/165$ and $392o_5/715$. For $q=(n_1^2-n_2^2)/2$ and $o=n_1n_2n_3$ they are $896o/1485$ and $-1568(1-3n_3^2)o/6435$. A direct solution of the third-order vacuum equations gives the same two pairs~\cite{RNcode}.

\smhead{An independent electric quadrupole}
A single gravitational quadrupole gives no cubic response. Two independent degree-two fields can give one. Let $p$ and $e$ be the dimensional growing quadrupoles of the lapse and electric potential. In the same matching prescription, the mixed static interaction is
\begin{equation}
 \mathcal L_{2222}^{GE}=\frac{4K^9}{567}
 \big[-8\|\Pi_1 L_p e\|^2+17\|\Pi_3 L_p e\|^2\big].
 \label{s:twoquad}
\end{equation}
To obtain the two numbers, take a gravitational $P_2$ on the seed and vary the azimuthal number of the electric quadrupole. In units of $g_2^2 e_2$ the electric tails at $|m|=0,1,2$ are $0,-128/2205,-544/2205$. The squared bracket projections per unit norm of the electric shape are $9m^2(4-m^2)/15$ and $9m^2(9-m^2)/35$. The two nonzero rows therefore give the coefficients $(-64,136)/2835$ for the negative electric tail. Varying the quartic gives a factor $5/2$ as in Eq.~\eqref{s:STF}, with the opposite sign for electricity. The charging map multiplies the input bracket by $K^4$, and restoring the length in the action gives another $K$. For instance, $p=P_2(n_3)$ and $e=P_2(n_1)$ in mass units give $\mathcal L_{2222}^{GE}/K^9=68/735$. The two squares need not have the same sign when electric tides are applied.

\section{Reading the extremal logarithm from the exterior}\label{sec:overlap}

\smhead{A common angular basis}
For harmonics $q,o$ of degrees two and three define $H_j=\Pi_j(q^2)$. Multiplying solid harmonics and taking traces gives
\begin{align}
 K_2&=\Pi_3[o(72 H_0+54 H_2-198 H_4)]/7,\nonumber\\
 K_4&=\Pi_3[o(360 H_0-675 H_2-220 H_4)]/14,\nonumber\\
 U_5&=\Pi_5[o(-54 H_2+65 H_4)].
 \label{s:recouple}
\end{align}
For example, on a homogeneous quartic of zero mean, the degree-two part on the unit sphere is the flat Laplacian divided by 14. Applying this to $L_qo$ gives $B_2$, and subtracting $\vec n^{\,2} B_2$ gives its harmonic degree-four part. A second bracket and the same trace removal give Eq.~\eqref{s:recouple}. The level-four logarithms derived in Sec.~\ref{sec:ext} for a quadrupole and octupole without a dipole are
\begin{equation}
 \lambda_3[q,o]=\frac{5 K_2-2 K_4}{252},\qquad
 \lambda_5[q,o]=\frac{19}{396}U_5.
 \label{s:twoL}
\end{equation}
Here the arguments of the two maps are the angular shapes alone. Insert the linear transfer from Eq.~\eqref{s:transfer}. For the gravitational problem in the Letter it gives $-q$ and $-4o/5$ per unit amplitude. Since $F^2$ multiplies the first logarithm by $-20$, its degree-five coefficient is $16\lambda_5[q,o]$. Substituting in Eq.~\eqref{s:D5} yields Eq.~\eqref{eq:bridge} at every subextremal charge. In the limit $z\to1$ both rows of Eq.~\eqref{s:D5} give the same rescaled coefficient. The degree-three map in Eq.~\eqref{s:D3} is different from $\lambda_3$ even in that limit.

\smhead{Selecting one tower}
An alternative way to recover both horizon coefficients uses electric as well as gravitational tides. Set $E_\ell=-G_\ell$ for $\ell=2,3$, with no dipole. Define the dimensional angular fields
\begin{equation}
 \QQ=(E_2-G_2)q,\qquad \OO=\tfrac45(E_3-G_3)o .
\end{equation}
In the extremal charge-one units of Sec.~\ref{sec:ext} these coincide with the horizon data to first order. In this paragraph $\lambda_j=\lambda_j[\QQ,\OO]$ and all moments refer to the mixed term. Equation~\eqref{s:seed} gives
\begin{equation}
 e_\ell=-g_\ell,\qquad g_2q=-\tfrac12 K(M+Q)\QQ,\qquad
 g_3o=-\tfrac58 K^2(M+Q)\OO .
\end{equation}
The seed projections, Eqs.~\eqref{s:R} and \eqref{s:seed5} and Table~\ref{tab:seeds}, then give
\begin{align}
 L_3^G+L_3^E&=\tfrac18K^4(M+Q)^3\lambda_3,&
 L_5^G=-L_5^E&=-\tfrac3{16}K^4(M+Q)^3\lambda_5 .
\end{align}
Using $R_{32}=8/105$, $R_{31}=-16/525$ and $R_{52}=32/10395$ in Eq.~\eqref{s:boost} gives two exact relations,
\begin{align}
 (2M+5Q)\mathcal N_3-(5M+2Q)\mathcal E_3
    &=\tfrac{2}{105}K^9(M+Q)^3\lambda_3,\label{s:read3}\\
 \binom{\mathcal N_5}{\mathcal E_5}
    &=-\frac{2K^9(M+Q)^3}{24255}\binom{7M+4Q}{4M+7Q}\lambda_5 .
 \label{s:read5}
\end{align}
The first combination removes the order-$K^7$ moment common to the two potentials near positive extremality. In the second, the degree-five moments already start at $K^9$. Charge conjugation reverses both the background and applied electric fields. The tower selected at negative extremality therefore has $E_\ell=G_\ell$.

\smhead{The near-extremal hierarchy}
Use $Q=1$ and $M=\sqrt{1+K^2}$ in the remainder of this section. Hold the leading applied multipoles fixed and choose $E_1=\DD$ in the balanced dipole sector. Then $E_1-G_1=K^2\DD/2+O(K^4)$. In the seed, a degree-$\ell$ input from the $c=\ell-1$ tower costs $K^{\ell-1}$, while the other tower costs two more powers of $K$. A balanced dipole costs $K^2$. Thus the products $\QQ^2\OO$ and $\QQ^2\DD$ cost $K^4$ before the output factor in Eq.~\eqref{s:boost}. The mass-centered electric dipole and the two octupole moments start at $K^7$ in these sectors. With $H_j=\Pi_j(\QQ^2)$ write
\begin{align}
 \mathcal N_3&=K^7D_7+K^9 N_9+O(K^{11}),&
 \mathcal E_3&=K^7D_7+K^9 E_9+O(K^{11}),\\
 D_7&=\Pi_3\!\left[\DD\!\left(\tfrac{64}{147}H_2-\tfrac{16}{49}H_4\right)
       +\OO\!\left(-\tfrac87 H_0+\tfrac{93}{49}H_2+\tfrac{44}{49}H_4\right)\right],\nonumber\\
 \mathcal E_1&=K^7\Pi_1\!\left[\DD\!\left(-\tfrac{160}{63}H_0+\tfrac{40}9 H_2\right)
       +\OO\!\left(\tfrac{80}{63}H_2-\tfrac{20}{21}H_4\right)\right]+O(K^9).\nonumber
\end{align}
The combination measuring the full level-four octupole obstruction is
\begin{equation}
 E_9-N_9+\tfrac3{14}D_7=-\tfrac{16}{735}\lambda_3 .
 \label{s:combination}
\end{equation}
For the $\QQ^2\OO$ term in the selected tower it follows by expanding Eq.~\eqref{s:read3}. For the dipole and the other tower the same projection of the seed equations gives Eq.~\eqref{s:combination}~\cite{RNcode}. The mixed quadrupole of Sec.~\ref{sec:worldline} also starts at $K^7$. The leading power refers to each indicated monomial.

\smhead{Resolution of the logarithm}
At fixed $t=\rho/K$ scale both potentials by $K^{-1}$, the quotient metric by $K^{-2}$ and choose the electric gauge with leading potential $t$. Write $d=t^2-1$. The throat limit has $N=\sqrt d$, $\Phi=t$ in these units. To find the homogeneous modes of the scalar $F^2$, perturb the throat by a harmonic $Y_\ell$ with $J=\ell(\ell+1)$, $\ell\ge2$,
\begin{equation}
 \delta\log N=U Y_\ell,\qquad \delta\Phi=\phi Y_\ell,\qquad
 \dd\bar s^2=\dd t^2+d(1+2H Y_\ell)\dd\Omega^2 .
\end{equation}
In this linear polar gauge $\delta F^2=-4\phi' Y_\ell$, where a prime is $\partial_t$. The angular and mixed Ricci equations give
\begin{equation}
 (dH)''=J H,\qquad \phi=t U+\tfrac12 dH' .
\end{equation}
Substituting the second equation in the lapse equation and setting $Z=U-H$, we obtain
\begin{equation}
 d Z''=J U,\qquad d\phi''-J\phi=2d Z',
\end{equation}
where the second relation is Maxwell's equation. Differentiate it once and eliminate $U$ to obtain
\begin{equation}
 \partial_t\left(d\partial_t\binom{\phi'}{Z}\right)=
 \begin{pmatrix}J+4&2(J-2)\\ 2&J-2\end{pmatrix}\binom{\phi'}{Z}.
 \label{s:throat}
\end{equation}
The eigenvalues are $c(c+1)$ with $c=\ell-1,\ell+1$. Thus the regular scalar modes are $P_c(t)$. For $\ell=5$ only $c=4$ can resonate with a quartic source. For example, $H=P_5'$, $U=-d P_4''/2$ and $\phi=3d P_4'$ give $\phi'=60P_4$.

At the first resonance the lower fields supply a polynomial source. The highest power $t^4$ fixes its $P_4$ projection. Differentiating in the degree as in Eq.~\eqref{s:degree} gives the regular resonant solution. Its decaying coefficient relative to the unit growing logarithm is the derivative at the integer $c$ of
\begin{equation}
 \mathcal R(\nu)=
 \frac{\tan(\pi\nu)\Gamma(\nu+1)^2}
 {2^{2\nu+1}\Gamma(\nu+\tfrac12)\Gamma(\nu+\tfrac32)} ,
 \qquad \mathcal R'(2)=\frac4{45},\qquad \mathcal R'(4)=\frac{64}{11025}.
\end{equation}
In the overlap $K\ll\rho\ll1$ the $c=4$ part of $F^2$ contains
\begin{equation}
 -20(\lambda_3+\lambda_5)
 \left[\left(\rho^4-\tfrac67K^2\rho^2+\tfrac3{35}K^4\right)\log\rho
       +\cdots+\tfrac{64}{11025}K^9\rho^{-5}\right].
 \label{s:resolve}
\end{equation}
The ellipsis includes the regular polynomial that depends on the matching scale.

For $\ell=5$ compare the independent odd parts, defined after identifying the lower fields and removing the displacement in Eq.~\eqref{s:gauge}. The raw coefficient of $\rho^{-5}$ in the full scalar can include even powers of $K$. Let $D_5=k^9 D_*+O(k^{11})$. The output matrix in Eq.~\eqref{s:boost} gives the same leading coefficient in the electric potential at positive extremality. Outside the throat the leading odd perturbation therefore has $\delta b=0$ in Eq.~\eqref{s:reduced}. With $s=\rho$ on the extremal background the quotient metric stays flat, and $\delta h$ is harmonic. Per unit $k^9 A^2B$ the decaying solution is
\begin{equation}
 \delta h=-D_*s^{-6},\qquad
 \delta N=\delta\Phi=\frac{D_*}{s^4(1+s)^2},\qquad
 \delta F^2=-\frac{4}{(1+s)^2}\partial_s\delta\Phi
          =16D_* s^{-5}+O(s^{-4}).
 \label{s:16}
\end{equation}
At large $s$ the lapse sets the normalization. Here $K=k+O(k^3)$ and $s=M\varrho$ with $M=1+O(k^2)$, so the unit change does not affect the leading coefficient. Matching at small $s$ gives $16D_*=(64/11025)\mathcal H_5$, independently of the finite-charge coefficient in Eq.~\eqref{s:D5}.

At $\ell=3$ the $c=2$ sector also contributes to $\rho^{-5}$ through the subleading term of its decaying solution. The radial power alone cannot isolate Eq.~\eqref{s:resolve}. To avoid a spurious term in the $c=2$ source one must also remove the angular coordinate shift at second order acting on the linear scalar~\cite{RNcode}.

Matching the growing logarithm at a fixed exterior scale replaces $\log t$ by $\log t+\log K$, adding a regular $c=4$ polynomial times $\log K$. Its leading coefficient in $\rho$ is one. In the affine normalization $r=\rho-K$ of the undistorted background the fourth derivative in this sector gives
\begin{equation}
 \left.\partial_r^4 F^2\right|_{r=0,\,c=4}=480(\lambda_3+\lambda_5)\log(1/K)+O(1).
\end{equation} The regular solution at each $K>0$ thus encodes the differentiability lost in the extremal limit.

An exactly extremal multicenter response~\cite{Gounis:2025tmt} and the quantum tidal response of a scalar probe~\cite{Cano:2026scd,Bhattacharjee:2026nmo} use different limits. Equations~\eqref{s:read3} and \eqref{s:read5} follow from the classical exterior at $K>0$.

\section{The extremal equations and the first horizon logarithm}\label{sec:ext}

\smhead{Horizon data}
Take the extremal background with $M=Q=1$ and fix the electric gauge so that $\Phi$ vanishes at the horizon. In Gaussian null coordinates use
\begin{equation}
 g_{vr}=1,\quad g_{rr}=g_{rA}=0,\quad
 g_{vA}=O(r^3),\quad g_{AB}|_{r=0}=\Omega_{AB},\qquad A_v=r\,a .
 \label{s:cut}
\end{equation}
The condition $g_{vA}=O(r^3)$ fixes the cut of the null generators. The transverse coordinate $r$ is affine along the crossing null geodesics. We take $\partial_v=\partial_{t_{\rm K}}$, with the same time normalization as in Sec.~\ref{sec:seed}. A further rescaling $v'=b v,\ r'=r/b$ preserves $g_{v'r'}=1$ but multiplies the $r^4\log r$ coefficient by $b^4$ at fixed applied amplitudes. Unlike rigidity problems with a positive cosmological constant~\cite{Katona:2024oah,Zhou:2026zfo}, both towers here supply free data. We assume an exterior expansion in integer powers of $r$ with coefficients polynomial in $\log r$. It can be differentiated term by term, with a remainder of successively higher order. Level $n$ labels the radial power $r^n$ in $a$, independently of the order in the applied field.

The static spectrum has a Majumdar-Papapetrou tower with $c=\ell+1$ and a second tower with $c=\ell-1$ starting at $\ell=2$~\cite{HKS2022AdS,ChenDeRhamTolley2025,Li:2018knr,Kolanowski:2021tje}. Each free datum is the projection of the ordinary coefficient of $a$ at its resonant degree. We denote the level-one monopole by $s_0$, the quadrupole by $\QQ$, and the level-two modes by $\DD,\OO$. At every level the antipodal map combined with $(v,r)\mapsto(-v,-r)$ reverses the sign of both free modes, since $(-1)^{n+\ell}=-1$ for $\ell=n\pm1$. The obstruction is therefore odd under simultaneous reversal of all free amplitudes, including the monopole.

No nonlinear obstruction occurs below level three. At level three only products of three level-one data can contribute. For the rotational representations $V_\ell$ one has
\begin{align}
 \mathrm{Sym}^2 V_2&=V_0\oplus V_2\oplus V_4,\nonumber\\
 \mathrm{Sym}^3 V_2&=V_0\oplus V_2\oplus V_3\oplus V_4\oplus V_6 .
\end{align}
The target degrees two and four occur at most once for each power of $s_0$. Every allowed map is nonzero on a zonal quadrupole unless its multiplier vanishes. The common-axis solution of Sec.~\ref{sec:axis} sets each multiplier to zero.

\smhead{Extracting a logarithm}
The static Einstein-Maxwell equations in the quotient by the Killing field give a convenient scalar recurrence. In geodesic polar coordinates put
\begin{align}
 \dd\bar s^2&=\dd s^2+s^2\gamma_{AB}\dd x^A\dd x^B,\qquad
 h=\frac{2}{N+\Phi},\qquad b=\frac{\Phi-N}{2},\qquad Z=(1-hb)^{-1},\nonumber\\
 \bar\Delta b&=-2hZ|\dd b|^2,\qquad \bar\Delta h=-2bZ|\dd h|^2,\qquad
 \bar R_{ij}=4Z^2(h_i b_j+b_i h_j).
 \label{s:reduced}
\end{align}
The norms in this line use $\bar g$ and subscripts on $h,b$ denote derivatives. Here $b$ is a potential, unrelated to the angular metric perturbation of Sec.~\ref{sec:seed}. Define
\begin{equation}
 D=s\partial_s,\quad H=sh,\quad B=b/s,\quad V=(D-1)H,\quad W=(D+1)B,\quad
 \mathsf K=\tfrac12\gamma^{-1}D\gamma,\quad p=\tr\mathsf K .
\end{equation}
In particular $\Phi=s(H^{-1}+B)$ and $N=s(H^{-1}-B)$. The throat has $H=1,\ B=0,\ \gamma=\Omega$. Using $s^2\bar\Delta=D^2+(1+p)D+\Delta_\gamma$, the two scalar equations and the radial Ricci equation give
\begin{align}
 [(D+1)(D+2)+\Delta_\Omega]B&=-pW-(\Delta_\gamma-\Delta_\Omega)B
                            -2HZ(W^2+|\dd B|_\gamma^2),\nonumber\\
 [(D-1)D+\Delta_\Omega]H&=-pV-(\Delta_\gamma-\Delta_\Omega)H
                            -2BZ(V^2+|\dd H|_\gamma^2),\nonumber\\
 (D+1)p&=-\tr(\mathsf K^2)-8Z^2 V W .
 \label{s:radrec}
\end{align}
All norms on the right are angular. At linear order the shape change is pure trace. Through cubic order write $\gamma=e^{2\psi}(\Omega+P+\cdots)$ with $P$ trace free and quadratic. Then $p=2D\psi$ in the area parametrization and $\tr(\mathsf K^2)=p^2/2$ to the required order. The trace-free radial curvature equation gives
\begin{equation}
 D(D+1)P_{AB}=-8(D_A H_1 D_B B_1+D_A B_1 D_B H_1)^{\tf},
 \label{s:shear}
\end{equation}
where the subscript $1$ denotes the part linear in the amplitudes. In the angular Laplacian keep $e^{-2\psi}[\Delta_\Omega f-D_A(P^{AB}D_B f)]$ to this order. In the gradient norms only the conformal factor is needed.

For a unit level-one quadrupole $P_2(x)$, $x=n_3$, the linear coefficients of $(B,H,p)$ are $(1/2,-1/2,4)P_2$. For example, at the next order
\begin{equation}
 (12+\Delta_\Omega)B_{\QQ^2}=-18P_2^2-\tfrac12|D_\Omega P_2|^2,\qquad
 B_{\QQ^2}=-\tfrac7{20}P_0-\tfrac{13}{14}P_2+\tfrac{36}{35}P_4.
 \label{s:quadstep}
\end{equation}
At a general level $n$ first assemble the right side $S_B$ of the first equation~\eqref{s:radrec}. The degree $n+1$ log is the resonant projection divided by the indicial slope $2n+3$, then converted to $a$. At degree $n-1$ first insert the ordinary coefficient of $B$ into the trace and $H$ equations to obtain $S_H$. Explicitly,
\begin{align}
 \lambda_{n+1}&=\frac{2(n+2)}{(2n+1)(2n+3)}\Pi_{n+1}S_B,\qquad
 \Pi_{n-1}B_n=\frac{\Pi_{n-1}S_B}{(n+1)(n+2)-n(n-1)},\nonumber\\
 \lambda_{n-1}&=-\frac{\Pi_{n-1}S_H}{2n-1}.
 \label{s:slopes}
\end{align}
At the first logarithm only the homogeneous linear transformation to the affine cut is needed. Its factors are the same as in the linear exterior derived in Sec.~\ref{sec:sources}.

\smhead{Level four}
Use $H_j=\Pi_j(\QQ^2)$ for the angular projections in the following formulas. At this weight the products come from levels $1,1,2$. Contributions involving $s_0$ have multiplicity one where allowed, and vanish by the common-axis solution. Inserting the quadratic solutions into Eq.~\eqref{s:slopes} gives
\begin{align}
 \lambda_3&=\Pi_3\left[\DD\left(-\tfrac{20}{21}H_2+\tfrac57H_4\right)
                  +\OO\left(\tfrac{15}{28}H_2-\tfrac{55}{126}H_4\right)\right],\nonumber\\
 \lambda_5&=\Pi_5\left[\OO\left(-\tfrac{57}{22}H_2+\tfrac{1235}{396}H_4\right)\right],
 \qquad [r^4\log r]\,a=\lambda_3+\lambda_5 .
 \label{s:level4}
\end{align}
For a Cartesian evaluation, put
\begin{equation}
 \QQ=\vec n^{\,\mathsf T}S\vec n,\qquad I_j=\tr S^j,\qquad
 B_S=\vec n^{\,\mathsf T}(S^2-I_2\unit/3)\vec n .
\end{equation}
The three projections are
\begin{equation}
 H_0=\tfrac{2}{15}I_2,\qquad H_2=\tfrac47 B_S,\qquad H_4=\QQ^2-H_0-H_2 .
 \label{s:H}
\end{equation}
Equation~\eqref{s:recouple} proves the octupole identities~\eqref{s:twoL}. The dipole term alone is
\begin{equation}
 \lambda_{3D}=\tfrac5{63}\Pi_3 L_{\QQ}^2\DD .
\end{equation}
By Eq.~\eqref{s:kernel}, $\lambda_5=0$ requires $\OO=0$ or a common axis of $\QQ,\OO$ when $\QQ\ne0$. In either case the octupole term in $\lambda_3$ vanishes. Since $L_{\QQ}\DD$ is a quadrupole, the absence of the degree-three part of $L_{\QQ}^2\DD$ would make $L_{\QQ}\DD$ proportional to $\QQ$ by Eq.~\eqref{s:wronskian} with $l=j=2$. It is orthogonal to $\QQ$ by Eq.~\eqref{s:parts}, so it must vanish. A nonzero dipole generates rotations about its axis. This proves the level-four criterion, including the possibility that both $\DD$ and $\OO$ vanish.

\smhead{Examples}
For the unit vectors $\hat{\vec s}_i$ to the vertices of an equilateral triangle in the equatorial plane with one vertex at $\phi=0$,
\begin{equation}
 \sum_i\hat{\vec s}_i=0,\qquad
 \sum_iP_2(\vec n\cdot\hat{\vec s}_i)=-\tfrac32P_2(n_3),\qquad
 \sum_iP_3(\vec n\cdot\hat{\vec s}_i)=\tfrac{15}8\sin^3\theta\cos3\phi .
\end{equation}
The discrete rotations and equatorial reflection leave no invariant vector and enforce balance. For the normalized horizon shapes $\QQ=P_2(n_3)$ and $\OO=o=\sin^3\theta\cos3\phi$ the result is
\begin{equation}
 \lambda_3=-o/14,\qquad \lambda_5=\tfrac{19}{44}(1-9n_3^2)o,\qquad
 [r^4\log r]F^2=-20(\lambda_3+\lambda_5).
 \label{s:tri}
\end{equation}
Equation~\eqref{eq:triangle} uses the applied amplitudes. The factor $-4/5$ between the two products accounts for the sign and magnitude. A second example, with three half-turn symmetries, takes $\QQ=(n_1^2-n_2^2)/2$ and $\OO=n_1n_2n_3$. Then $\lambda_3=\OO/63$ and $\lambda_5=-19(1-3n_3^2)\OO/99$. This tide also requires no balancing dipole.

\section{The obstruction beyond level four}\label{sec:level5}

There are two ways to pass the level-four test with $\QQ\ne0$. The quadrupole may have distinct eigenvalues while $\DD=\OO=0$, or all data so far may be axisymmetric. The first case always fails at the next level. In the second, the first datum that breaks the symmetry fixes the first logarithm.

\smhead{A discriminant at level five}
Set $\DD=\OO=0$. Let $X,Y$ be the ordinary free projections of $a$ at level three, of degrees two and four. We use the raw affine coefficients, without subtracting descendants of lower modes. Write
\begin{equation}
 [r^5\log r]\,a=F+G,\qquad F\in V_4,\quad G\in V_6.
\end{equation}
At this weight the only partitions into an odd number of lower, nonvanishing levels are $1+1+3$ and $1+1+1+1+1$. Couplings with a single quadrupole and the monopole in the first partition vanish by multiplicity one and the zonal zero. For the second partition a pure quadrupole or four quadrupoles and a monopole can contribute. In the notation of Eq.~\eqref{s:H} the pure terms are
\begin{align}
 F_*&=\frac{4881344}{8085825}\Pi_4\!\left[\QQ(I_3\QQ-I_2B_S)\right],&
 G_*&=\frac{1071392}{353925}\Pi_6\!\left[\QQ(I_2\QQ^2-6B_S^2)\right].
 \label{s:pure5}
\end{align}
With all lower data retained the recurrence gives
\begin{align}
 F={}&F_*+\tfrac{3808}{7425}s_0\Pi_4[I_2\QQ^2-6B_S^2]
 +\Pi_4\!\left[X\left(-\tfrac{175}{99}H_2+\tfrac{35}{18}H_4\right)
            +Y\left(\tfrac{189}{275}H_2-\tfrac{182}{297}H_4\right)\right],\nonumber\\
 G={}&G_*+\Pi_6\!\left[Y\left(-\tfrac{15484}{3575}H_2+\tfrac{3871}{715}H_4\right)\right].
 \label{s:full5}
\end{align}
To reproduce these polynomials directly in the affine cut, use $g_{vv}=-r^2/\beta$, $g_{vA}=rP_A/\beta$ and
\begin{equation}
 \dd t_{\rm K}=\dd v-\beta\,\frac{\dd r}{r^2}-P_A\frac{\dd x^A}{r},\qquad
 (r\partial_r-1)P_A=D_A\beta,\qquad F_{\rm em}=\dd(ra)\wedge\dd t_{\rm K}.
\end{equation}
Insert the lower coefficients in the $rr,vr$ Einstein equations in Ricci form and the contravariant $v$ Maxwell equation. At weight $n>1$ define $S_{rr},S_{vr},S_{\rm M}$ as the residuals with the new fields set to zero, at powers $n-2,n,n-1$ respectively. For angular eigenvalue $J=\ell(\ell+1)$, eliminate the trace $\tau=2S_{rr}/[n(n-1)]$ and put $U=n\tau/2-S_{vr}$, $V=n\tau/2-S_{\rm M}$. The remaining two rows are
\begin{equation}
 \begin{pmatrix} A&B\\ C&D\end{pmatrix}\binom{\beta_n}{a_n}
 =\binom{U}{V},\qquad
 A=\frac{n+1}{2}\left(n+2-\frac{J}{n-1}\right),\quad
 B=2(n+1),\quad C=-\frac{J}{n-1},\quad D=J-n(n+1).
 \label{s:pencil}
\end{equation}
Use the angular and mixed Einstein equations for the trace-free metric. Since $r^n\log r=\partial_n r^n$, at a simple zero of the determinant the residue of the second component gives the logarithm in $a$,
\begin{equation}
 \Delta(n,\ell)=-\frac{n+1}{2(n-1)}(n-\ell-1)(n-\ell+1)(n+\ell)(n+\ell+2),\qquad
 \lambda_\ell=\frac{\Pi_\ell(AV-CU)}{\partial_n\Delta(n,\ell)} .
 \label{s:residue}
\end{equation}
The scalar recurrence of Sec.~\ref{sec:ext} suffices at cubic order. The affine calculation uses the full angular metric through weight four for Eq.~\eqref{s:full5}. Both the recurrence and the component polynomials are available~\cite{RNcode}.

Diagonalize $S$ with eigenvalues $\mu_i$. Write $(x,y,z)=(n_1,n_2,n_3)$ locally and set
\begin{equation}
 \QQ=a_0P_2(z)+\tfrac12 b_0(x^2-y^2),\qquad a_0=\mu_3,\qquad b_0=\mu_1-\mu_2.
\end{equation}
For $J=F,G$ of degree $j=4,6$, define its value and a difference of its second derivatives at the pole,
\begin{equation}
 J_0=J(\vec e_3),\qquad J_2=\frac{(D_x^2-D_y^2)J(\vec e_3)}{j(j-1)}.
\end{equation}
Here $D_x,D_y$ use the two orthonormal principal directions at $\vec e_3$. The following combination removes every adjustable term.
\begin{align}
 158(3a_0F_0-b_0 F_2)+13(17a_0G_0-5b_0G_2)
 &=\frac{1600}{18711}\,b_0^2(9a_0^2-b_0^2)^2\nonumber\\
 &=\frac{25600}{18711}\prod_{i<j}(\mu_i-\mu_j)^2 .
 \label{s:disc}
\end{align}
For a short check, average $X,Y$ over the three principal reflections. The two evaluations are unchanged, and it suffices to substitute
\begin{align}
 X&\in\mathrm{span}\{P_2(z),x^2-y^2\},\nonumber\\
 Y&\in\mathrm{span}\{P_4(z),(7z^2-1)(x^2-y^2),x^4-6x^2y^2+y^4\}.
\end{align}
To project a homogeneous polynomial $P_d$ of degree $d$ onto its traceless part use
\begin{equation}
 \mathscr T_d P_d=\sum_{i=0}^{\lfloor d/2\rfloor}
 \frac{(-1)^i(2d-2i-1)!!}{2^i i!(2d-1)!!}
 (\vec n^{\,2})^i\Delta_{\mathbb R^3}^iP_d .
\end{equation}
Lower projections follow by tracing first. For $\ell=d-2i$ divide $\mathscr T_\ell\Delta_{\mathbb R^3}^iP_d$ by $2^ii!\prod_{p=1}^i(2\ell+2p+1)$. With this rule all five basis elements and the $s_0$ term give zero on the left of Eq.~\eqref{s:disc}. For $F_*,G_*$ the two parentheses give respectively $-610168/56600775$ and $535696/3893175$ times $b_0^2(9a_0^2-b_0^2)^2$. Equation~\eqref{s:disc} excludes cancellation for every triaxial shape. At this fifth radial level, cubic and quintic products of the free data can both contribute.

\smhead{First departure from a common axis}
Take $\QQ=q_0P_2(z)$ and let level $c\ge2$ be the first with $m\ne0$. Use the harmonics
\begin{equation}
 \phi_{j,m}=\frac{j!}{(j+m)!}(x+i y)^m P_j^{(m)}(z),\qquad
 \phi_{j,-m}=\overline{\phi_{j,m}}\quad(m\ge0).
 \label{s:basis}
\end{equation}
Here parentheses indicate an ordinary derivative. At level $c$ write the amplitudes of degrees $c-1,c+1$ as $X_m,Y_m$. A term involving one such input needs two further positive weights by parity. At weight $c+2$ both must be one, and the terms with a monopole vanish by the zonal zero. Set $u=m^2$ and $H_j(u)=[(j+1)^2-u][(j+2)^2-u]$ in the matrix below.
\begin{align}
 \binom{\lambda_{c+1,m}}{\lambda_{c+3,m}}
 &=q_0^2 u\begin{pmatrix}-a_cH_{c-1}(u)&b_c(3c^2+9c+5-5u)\\0&-d_cH_{c+1}(u)\end{pmatrix}
 \binom{X_m}{Y_m}, \label{s:higher}\\
 a_c&=\frac{6(c+4)(2c^2+7)}{c(c+1)^2(c+2)(2c-1)(2c+1)(2c+3)(2c+5)},\nonumber\\
 b_c&=\frac{18(c-1)(c+4)}{(c+1)(c+2)^2(2c+1)(2c+3)(2c+5)^2},\qquad
 d_c=\frac{6(c-1)(c+4)(2c^2+12c+25)}{(c+1)(c+2)^3(c+3)(2c+3)(2c+5)^2(2c+7)}.\nonumber
\end{align}
A column is present only for an allowed input. For instance, at $(c,m)=(2,1)$ the matrix including $u$ is
\begin{equation}
 \begin{pmatrix}-4/21&1/42\\0&-19/154\end{pmatrix},\qquad
 \det=\frac{38}{1617}.
\end{equation}

To derive the angular dependence, the two quadrupoles allow multiplication by $1,z^2,z^4$ followed by projection. Use
\begin{equation}
 z\phi_{j,m}=\frac{(j+1)^2-u}{(j+1)(2j+1)}\phi_{j+1,m}
                +\frac{j}{2j+1}\phi_{j-1,m}.
\end{equation}
A rise by four has a single path, eliminated by the $m=0$ zero. A rise by two requires both ascending factors in $H_j(u)$, leaving at most a linear polynomial in $u$ with zero constant. No change in degree gives at most a quadratic, also with zero constant. Thus one test per diagonal and two for the remaining entry suffice.

To compute the radial factors in Eq.~\eqref{s:higher}, use $m=c-1$ in the first column and $m=c+1,c$ in the second. On $(x+iy)^m f(z)$ the sphere Laplacian acts on $f$ by
\begin{equation}
 (1-z^2)f''-2(m+1)zf'-m(m+1)f.
\end{equation}
For a unit input of degree $j$ the linear coefficients $(B,H,p)$ of Eq.~\eqref{s:radrec}, after stripping the input harmonic, are $(0,-1,0)$ in the first column and $(b,-3b/(2j-1),8b)$ with $b=(2j-1)/[2(j+1)]$ in the second. At weights $2,c+1$ invert first for $B$, then $p,\psi,H$, with the shear~\eqref{s:shear}. The three tests start with $f=1,1,z$ up to normalization. For the cubic projection in Eq.~\eqref{s:slopes} the only integrals required are
\begin{equation}
 \int_{-1}^1 z^{2a}(1-z^2)^m\,\dd z
 =\mathrm B(a+\tfrac12,m+1)
\end{equation}
with $\mathrm B$ the beta function. Substitution gives the three rational functions above. For $1\le |m|\le c-1$ both diagonal entries are negative. For $|m|=c,c+1$ only $Y_m$ exists and the lower entry is strictly negative. The map is therefore injective for every $c$.

\smhead{Regular polygons}
For $N$ equal sources on a regular polygon, azimuths are multiples of $N$ and $\ell+m$ is even. For $N\ge3$ the first nonaxisymmetric degree is $N$. Its slow mode has $c=N-1$ and shape $\epsilon_T\sin^N\theta\cos N\phi$ with the azimuth measured from a vertex. Whenever this mode and $q_0$ are nonzero, Eq.~\eqref{s:higher} gives
\begin{align}
 [r^{N+1}\log r]F^2
  &=-4(N+2)q_0^2\epsilon_T\sin^N\theta\cos N\phi
   \left[\alpha_N+\beta_N\big((2N+3)\cos^2\theta-1\big)\right],\nonumber\\
 \alpha_N&=-\frac{18N(N-1)(N-2)(N+3)}{(N+1)^2(2N+1)(2N+3)^2},\qquad
 \beta_N=-\frac{6N(N-2)(N+3)(2N^2+8N+15)}{(N+1)^2(2N+3)^2(2N+5)} .
 \label{s:polygon}
\end{align}
For $N=3$ this reduces to Eq.~\eqref{s:tri}. The northern hemisphere in Fig.~\ref{fig:polygons} is mapped to the disk with radius $\sqrt2\sin(\theta/2)$. The other hemisphere is its mirror image.

\section{Why a common axis removes every obstruction}\label{sec:axis}

\smhead{Local analytic solution}
In Weyl coordinates $u=\Phi+N$ and $w=\Phi-N$ obey
\begin{equation}
 (u-w)\nabla^2\binom{u}{w}=2\binom{|\nabla u|^2}{-|\nabla w|^2},
 \label{eq:weyl}
\end{equation}
with derivatives on a flat three-dimensional base.
Here we set the throat radius to two, so the leading Weyl potentials are $u=s$, $w=0$. Multiplying both potentials by two at fixed Weyl coordinates restores unit radius. We use $\rho_W,\zeta$ on the flat Weyl base and set
\begin{equation}
 \dd s_4^2=-N^2\dd t_{\rm K}^2+
 N^{-2}\left[e^{2\kappa}(\dd\rho_W^2+\dd\zeta^2)+\rho_W^2\dd\phi^2\right],
 \quad s^2=\rho_W^2+\zeta^2,\quad x=\zeta/s=\cos\theta .
\end{equation}
For the two axis functions $\alpha,\beta$ prescribe
\begin{equation}
 w(s,1)=s^2\alpha(s),\qquad 1/u(s,1)=1/s+\beta(s).
 \label{s:axisdata}
\end{equation}
If the functions are holomorphic at zero and real on the real axis, there is a unique local analytic solution with the stated leading terms and a regular axis. The metric and field strength extend analytically through the horizon. For arbitrary formal axis data there is a unique series, free of logarithms, even among expansions allowing powers of $\log s$.

To identify the free coefficients expand $u=s(1+\sum_{n\ge1}U_ns^n)$ and $w=s\sum_{n\ge1}V_ns^n$. At weight $n$ Eq.~\eqref{eq:weyl} takes the form
\begin{equation}
 \mathcal L_{n+1}V_n=S_n^V,\qquad
 \mathcal L_{n-1}U_n=2V_n+S_n^U,\qquad
 \mathcal L_j f=\partial_x[(1-x^2)\partial_x f]+j(j+1)f .
 \label{s:legendre}
\end{equation}
The sources use lower weights. There are two possible obstructions, along $P_{n+1}$ and $P_{n-1}$. Since $P_j(1)=1$, the two values on the north axis fix the two free coefficients successively. The factorization below removes both obstructions.

\smhead{Factorization}
Set $h=1/u,\ q=w$ locally and introduce
\begin{equation}
 \mathsf M(h,q)=\frac{1}{1-hq}
 \begin{pmatrix}1+hq&-2h\\-2q&1+hq\end{pmatrix},\qquad
 J_i=\mathsf M^{-1}\partial_i\mathsf M .
\end{equation}
Equation~\eqref{eq:weyl} is equivalent to
\begin{equation}
 \partial_{\rho_W}(\rho_W J_{\rho_W})+\partial_\zeta(\rho_W J_\zeta)=0 .
\end{equation} Denote the north-axis matrix by $\mathsf m$. For the spectral variable $\tau$ set
\begin{equation}
 W=\zeta+\frac{\rho_W}{2}(\tau^{-1}-\tau),\qquad
 \tau_\pm=(\zeta\pm s)/\rho_W .
\end{equation}
We seek $\mathsf m(W)=YX$ with $X(0)=\unit$. Coefficient by coefficient $X^{\pm1}$ may have poles only at $\tau_+,\infty$ and $Y^{\pm1}$ only at $\tau_-,0$. The field is recovered as $Y(\infty)$. To see the field equation, differentiate at fixed $W$ using
\begin{equation}
 \mathcal D=\dd+\frac{\tau(1-\tau^2)\dd\rho_W+2\tau^2\dd\zeta}{\rho_W(1+\tau^2)}\partial_\tau .
\end{equation}
The factored symbol is constant under $\mathcal D$. It follows that
\begin{equation}
 \frac{1+\tau^2}{\tau}(\mathcal D X)X^{-1}
 =-\frac{1+\tau^2}{\tau}Y^{-1}\mathcal D Y .
\end{equation}
Away from zero and infinity the two sides have disjoint possible poles. At zero the expression is regular and at infinity it has at most a simple pole. Writing $X=\unit+\tau X_1+\cdots$ gives the common value and, by evaluating at $\tau=\pm i$, the currents
\begin{equation}
 \frac{\dd(\rho_W X_1)}{\rho_W}-\tau\,\mathsf M^{-1}\dd\mathsf M,
 \qquad
 \rho_W J_{\rho_W}=\partial_\zeta(\rho_W X_1),\qquad
 \rho_W J_\zeta=-\partial_{\rho_W}(\rho_W X_1).
 \label{s:currents}
\end{equation}
Their divergence equation follows by commuting derivatives. This argument uses the rational coefficients of the factors~\cite{Aniceto:2019rhg}.

\smhead{Removing the moving pole}
Put $p=\tau\cot(\theta/2)$ and conjugate the symbol by $\diag(s,1)$. Then
\begin{equation}
 \omega=W/s=x+\frac{1+x}{2p}-\frac{(1-x)p}{2},\qquad
 a=s\alpha(s\omega),\qquad b=s\beta(s\omega),
 \qquad \widehat{\mathsf m}=\mathsf M(1/\omega+b,a\omega^2).
\end{equation}
The throat symbol $\unit+N_0/\omega$ has just one off-diagonal entry, $(N_0)_{12}=-2$, and $N_0^2=0$. Its factors are
\begin{equation}
 Y_0=\unit+N_0\frac{p}{1+p},\qquad
 X_0=\unit+N_0\frac{(1-x)p}{1+x-(1-x)p}.
\end{equation}
The pole of $X_0$ moves with $x$. Remove both factors \emph{before} estimating the perturbation. With $J=(1-x)(1+p)/2$ and $D_0=1-a\omega(1+b\omega)$, multiplication gives
\begin{equation}
 Y_0^{-1}\widehat{\mathsf m}\,X_0^{-1}-\unit
 =\frac{2}{D_0}
 \begin{pmatrix}
 a\omega(b\omega-1+2J)&-b+a[(1-2J)^2+b\omega]\\
 -a\omega^2&a\omega(1+b\omega-2J)
 \end{pmatrix}\equiv\mathcal E .
 \label{s:jump}
\end{equation}
No reciprocal power of $\omega$ remains. Each Taylor coefficient of $\mathcal E$ is a finite Laurent polynomial in $p$ and a polynomial in $x$. To factor $\unit+\mathcal E=(\unit+Y_-)(\unit+X_+)$, split $\mathcal E-Y_-X_+$ into nonpositive and strictly positive powers of $p$. Since $\mathcal E=O(s)$ this determines the factors recursively. The products $Y_0(\unit+Y_-)$ and $(\unit+X_+)X_0$ have the required poles after undoing the scaling. Factorization is unique because the ratio of two choices has no poles and is fixed at $\tau=0$. The unit determinant and the identity $\sigma_1\mathsf M^{\mathsf T}\sigma_1=\mathsf M$ follow by uniqueness, using $\tau\mapsto-1/\tau$ to exchange the factors, where $\sigma_1$ exchanges the two rows. At $x=1$ the jump contains only nonpositive powers. Therefore $X_+=0$ there and extraction at infinity returns the prescribed data.

\smhead{Convergence and uniqueness}
For analytic data use the norm $\sum_j\|\mathcal E_j\|2^j$ on the Laurent series $\sum_j\mathcal E_j p^j$ on $|p|=2$~\cite{ClanceyGohberg1981}. On a complex neighborhood of $-1\le x\le1$, $\omega,J$ have bounded norm. The power series for $a,b$ and the geometric series for $1/D_0$ converge uniformly for small $|s|$, giving $\|\mathcal E\|\le C|s|$. The two projections have norm one.

On a ball of radius $2\|\mathcal E\|$ in the maximum of the two norms, the split equation maps the ball to itself and has Lipschitz constant at most $4\|\mathcal E\|$. The scaled field $(\unit+N_0)(\unit+Y_-(\infty))$ is analytic in $(s,x)$ and has the formal coefficients just constructed. Thus Eq.~\eqref{s:currents} holds by convergence. There is no requirement that the moving pole stay off the integration circle.

If two series first differ at weight $n$, their difference solves the homogeneous coupled system. Acting on a polynomial in $L=\log s$ multiplying $s^jP_l$, the radial part reduces to
\begin{equation}
 \partial_L^2+(2j+1)\partial_L+j(j+1)-l(l+1).
\end{equation}
On polynomials its kernel is zero unless $j=l$ for the nonnegative roots used here, in which case only constants survive. Including the triangular coupling of Eq.~\eqref{s:legendre}, the first differences are
\begin{equation}
 \delta w=s^{n+1}B_0P_{n+1},\qquad
 \delta(1/u)=s^{n-1}\big[A_0P_{n-1}+B_0P_{n+1}/(2n+1)\big].
 \label{s:axisdiff}
\end{equation}
The two axis data set $B_0$ and then $A_0$ to zero. This proves uniqueness of the series and, for analytic data, of the analytic germ.

\smhead{Crossing the horizon}
Elementary flatness fixes the integration constant in the quadrature for $\kappa$. Its equations give $\partial_s\kappa=(1-x^2)\chi_1$ and $\partial_x\kappa=s\chi_2$ for analytic $\chi_i$. Hence $\kappa=s(1-x^2)$ times an analytic function. The first coefficients are
\begin{align}
 w&=s^2\alpha(0)P_2+O(s^3),&
 \frac1u&=\frac1s+\beta(0)+\frac{\alpha(0)}3(P_2-1)+O(s),\nonumber\\
 \kappa&=4s\alpha(0)(1-x^2)+O(s^2),&
 \frac{e^\kappa}{N^2}&=\frac4{s^2}+\frac{8[\alpha(0)+\beta(0)]}{s}+O(1).
\end{align}
The residue is angle independent. Set $t_{\rm K}=v-g$, $\partial_s g=e^\kappa/N^2$ and choose the integration constant independent of $x$. Then $\partial_x g=O(s)$ is analytic. The pole in $\partial_s g$ cancels in the metric, and in $\dd\Phi\wedge\dd t_{\rm K}$ it multiplies $\partial_x\Phi=O(s^2)$. The metric tends to $2\,\dd v\,\dd s+4\,\dd\Omega^2$ and both fields are analytic, including in regular polar charts. Analyticity carries over to the affine chart.

Finally, at any finite order the two freely specified axial coefficients can be matched successively by polynomial axis data. Take the first difference at weight $n$ in Eq.~\eqref{s:axisdiff}. After restoring unit throat radius the leading difference of $b=(\Phi-N)/2$ is unchanged on passing from the Weyl to the geodesic radius, since the background $b$ vanishes. Equation~\eqref{s:transfer} and the linear fields preceding it give the slow affine difference $2(n+2)B_0/(2n+1)$. Once $B_0=0$, the quotient metric is unchanged at this weight and the fast affine difference is $-A_0$. This triangular map is invertible also at $n=1$.

An arbitrary common-axis sequence therefore has no logarithmic obstruction at any finite order. For an actual solution with the differentiated expansion of Sec.~\ref{sec:ext} this gives smoothness up to the horizon. Analytic extension across the horizon uses convergent axis data.

\section{Realizing the horizon data and measuring regularity}\label{sec:sources}

The local resonance requires external data that excite the second tower. With the usual global regularity and completeness hypotheses, static asymptotically flat electrovacuum with a degenerate component gives the Majumdar-Papapetrou class~\cite{Chrusciel:2006pc}. Its four-dimensional horizons are analytic~\cite{Hartle:1972ya}, in contrast with higher dimensions~\cite{Welch1995,CandlishReall2007}. These solutions have $E_\ell=G_\ell$ and hence $\QQ=\OO=0$. The second tower instead requires external support. Static distorted holes supported by exterior matter are familiar in the nondegenerate axisymmetric case~\cite{Geroch:1982bv,Fairhurst:2000xh}.

\smhead{Linear exterior and transfer}
Return to Eq.~\eqref{s:reduced}, $M=Q=1$, with $\Phi$ zero at the horizon. The background has flat $\bar g$, $h_0=1+1/s$, $b_0=0$ and $N_0=s/(1+s)$. For a degree-$\ell$ harmonic $Y$, $\ell\ge2$, the regular linear fields are
\begin{align}
 \delta b&=B_\ell s^\ell Y,&
 \delta h&=\left(A_\ell s^\ell-\frac{3B_\ell s^{\ell-2}}{2\ell-1}\right)Y,&
 \delta\bar g_{AB}&=\frac{8 B_\ell}{\ell-1}s^{\ell+1}Y\Omega_{AB} .
\end{align}
The first equation follows from the harmonicity of $\delta b$. The angular metric follows from the radial curvature equation, and its trace enters the equation for $\delta h$. Using $\delta N=-N_0^2\delta h-\delta b$ and $\delta\Phi-\delta N=2\delta b$, the growing moments fix
\begin{equation}
 B_\ell=(E_\ell-G_\ell)/2,\qquad A_\ell=-(E_\ell+G_\ell)/2 .
\end{equation}
The affine parameter satisfies $r=s$ to first order. The ordinary linear coefficients come from
\begin{equation}
 \delta a=r^{\ell-1}Y
 \left[B_\ell\left(1+\frac3{(2\ell-1)(1+r)^2}\right)
       -\frac{A_\ell r^2}{(1+r)^2}\right].
\end{equation}
In particular the raw coefficients at $\ell-1,\ell+1$ are
\begin{equation}
 \frac{\ell+1}{2\ell-1}(E_\ell-G_\ell),\qquad
 \frac{E_\ell+G_\ell}{2}+\frac{9(E_\ell-G_\ell)}{2(2\ell-1)} .
\end{equation}
The second term in the latter is inherited from the slow solution. The determinant in $(G_\ell,E_\ell)$ is $-(\ell+1)/(2\ell-1)$. For $\ell=1$ the metric would acquire a logarithm at the round vertex unless $B_1=0$. Thus, as identities between harmonics at linear order,
\begin{equation}
 \QQ=E_2-G_2,\qquad \DD=E_1=G_1,\qquad
 \OO=\tfrac45(E_3-G_3).
 \label{s:transfer}
\end{equation}
The dipole relation is force balance. It fixes $E_1-G_1$ at linear order but leaves their common value free. The static energy of a test body of equal charge and mass $m$ is $m(N-\Phi)=-2mb$. For higher orders the force-producing combination at the outer boundary must adjust. The relation~\eqref{s:transfer} fixes the leading cubic term even though the map of the full boundary data is nonlinear.

\smhead{Small exterior solutions}
On $0<s\le L$ fix the unit charge and common angular frame. Prescribe the two traces
\begin{equation}
 (h-h_0)|_L,\qquad \Pi_{\ge2} b|_L .
 \label{s:traces}
\end{equation}
We explain why small smooth traces can be chosen freely in this gauge. In Eq.~\eqref{s:reduced} write $S_{ij}$ for the Ricci source. Put $S_s=s^2S_{ss}$ and $(S_a)^A{}_B=\gamma^{AC} S_{CB}$. In three dimensions the full curvature is algebraic in the Ricci tensor. Its radial equations are
\begin{align}
 (D+1)\mathsf K&=-\mathsf K^2-S_a-\tfrac12(S_s-\tr S_a)\unit,&
 D\gamma&=2\gamma\mathsf K,\qquad \gamma(0)=\Omega.
 \label{s:metricode}
\end{align}
The remaining equations are constraints. Let $P$ be the trace reversal of $\bar R_{ij}-S_{ij}$. Equation~\eqref{s:metricode} sets $P_{AB}=0$. Once the scalar equations hold, the Bianchi identity, with $d_g=\sqrt{\det(s^2\gamma)}$, reduces to
\begin{equation}
 \partial_s(d_g P_{sA})=0,\qquad
 \partial_s(d_g P_{ss})+\partial_A(d_g\bar g^{AB}P_{sB})=0 .
\end{equation}
The weights below give $P_{sA}=O(s^{-1+\delta})$ and $P_{ss}=O(s^{-2+\delta})$, so the two integration constants vanish successively.

Use H\"older norms on rescaled annuli, with weight $\eta$ meaning that $s^{-\eta}$ times the field is bounded in the indicated norm. Take $j\ge2$, $0<\alpha,\delta<1$ and
\begin{equation}
 b\in C^{j+2,\alpha}_{1+\delta},\qquad h-h_0\in C^{j+2,\alpha}_{-1+\delta},
 \qquad \gamma-\Omega,\mathsf K\in C^{j+1,\alpha}_\delta .
\end{equation}
The inverses of $D$ and $D+1$ on positive weights integrate from zero with kernels $1/t$ and $1/s$, respectively. At $b=0$ the metric equation has zero source for any $h$. The integrated system~\eqref{s:metricode} has triangular invertible linearization in $\mathsf K,\gamma-\Omega$. It gives the metric analytically in the two potentials and uses at most one of their derivatives. The scalar residuals, which differentiate the metric at most once, are analytic in these spaces with target weights lowered by two.

The scalar linearization with traces~\eqref{s:traces} is triangular in $b,h-h_0$. Both diagonal operators are flat Laplacians. At weight $-1+\delta$ the Dirichlet Green integral has the required bound by splitting at $2s$, and the weight excludes the singular homogeneous monopole. At weight $1+\delta$ first take the Dirichlet solution with zero low traces. Subtract its value and linear Taylor polynomial at the origin. The subtracted harmonic polynomial changes only the unprescribed traces. The near integral is $O(s^{1+\delta})$, and the far Taylor remainder is bounded by a constant times
\begin{equation}
 s^2\int_{2s}^L t^{\delta-2}\,\dd t=O(s^{1+\delta}).
\end{equation}
No regular homogeneous solution with these traces and vanishing value and gradient at the origin remains. Scaled Schauder estimates give the derivative bounds. The implicit function theorem therefore gives local existence, uniqueness in this gauge and analytic dependence on the small traces.

\smhead{From the estimates to the horizon}
The relative unknowns $H-1,B,\gamma-\Omega,\mathsf K$ all start at positive weight. For the degree-$l$ scalar source $f_l$ the flat radial inverse has particular solution
\begin{equation}
 \frac1{2l+1}\left[s^l\int^s t^{1-l}f_l(t)\,\dd t
          -s^{-l-1}\int_0^s t^{l+2}f_l(t)\,\dd t\right].
\end{equation}
The first primitive starts at a fixed outer slice for modes above the target weight. Subtract the known powers and logarithms before applying the inverse to a remainder. In the nonlinear terms a remainder of positive weight $d$ gains at least $\delta$ upon multiplication by another relative field or its scaled derivative. Solve the linear triangular equations in order $B,\mathsf K,\gamma,H-1$, collecting homogeneous terms at the roots crossed. For smooth traces, differentiating the solution map along rotations gives bounds for all angular derivatives at the initial weight. At each subsequent step choose a noninteger cutoff between $d+\delta/2$ and $d+\delta$. The radial integrals above on the remaining modes are then bounded by inverse distances from the cutoff to the two roots. At large $l$ the factors are $O(l^{-1})$ each, including the prefactor $1/(2l+1)$. Thus the angular sums converge after any fixed number of differentiations by using sufficiently many derivatives of the source. The equations supply the scaled radial derivatives. Iteration gives the differentiated expansion to any finite order.

At first weight $b=s^2 b_2+\cdots$ and $h=s^{-1}+C-b_2+\cdots$. Thus $N=s-Cs^2+\cdots$ and the singular derivative of the ingoing time shift is $s^{-2}+2C/s$, independent of angle. Explicitly, write $v=t_{\rm K}+T_0(s)+\psi$, $T_0'=s^{-2}+2C/s$. The null condition gives
\begin{equation}
 \partial_s\psi=N^{-2}-T_0'
 -\frac{N^2s^{-2}|\dd_\Omega\psi|_\gamma^2}
 {1+\sqrt{1-N^4s^{-2}|\dd_\Omega\psi|_\gamma^2}},\qquad \psi(0,x)=0.
 \label{s:eikonal}
\end{equation}
After subtraction, the first term and its angular derivatives are bounded by powers of $\log s$. The characteristic equations have integrable coefficients near zero and give $\psi=O(s(1+|\log s|)^p)$ for finite $p$. Label each ray by its starting angle. Its spatial velocity $N^2\bar g^{-1}\dd(T_0+\psi)$ has unit quotient norm, so $r=s+O(s^5(1+|\log s|)^{2p})$. The cut is Eq.~\eqref{s:cut}. At the first logarithm the angular displacement acts trivially on the leading $\Phi=s$, giving the linear conversion in Eq.~\eqref{s:slopes}. Invertibility of the finite transfer and Eq.~\eqref{s:tri} give a nonzero leading cubic obstruction on an open dense set of the small freely varied data, also with $\DD=0$.

\smhead{A supported shell}
One asymptotically flat completion allows the stresses and current to adjust freely. No material equation of state is prescribed. Put a spherical shell of neutral matter outside $R>4m(R)$ in a charge-one background. For a smooth density $\mu$ of compact support, increasing on the inner ramp and positive on a plateau, take
\begin{equation}
 m'=4\pi R^2\mu,\qquad f=1-\frac{2m}{R}+\frac1{R^2},\qquad
 (\log N_b)'=\frac{m/R^2-1/R^3}{f},\qquad \Phi_b'=\frac{N_b}{R^2\sqrt f}.
\end{equation}
Here primes denote areal derivatives. The radial pressure is zero and the tangential pressure $R\mu(\log N_b)'/2$ is strictly below $\mu$ in magnitude with a uniform margin. In background proper distance add the electrovacuum distortion to these fields, multiplying it by a cutoff that falls from one to zero within the plateau. Define the matter tensor and current by the residual Einstein and Maxwell equations. The Bianchi identity gives force balance. On the inner ramp the first two derivatives of the background differ from vacuum by $O(\mu)$, since the proper-distance equations contain no derivatives of $\mu$ and its integral up to a point is bounded by its local value times the ramp width.

Both the undistorted and distorted inner fields solve the vacuum equations. The change in the matter residual on the ramp is therefore $O(\epsilon\mu)$ for a distortion of size $\epsilon$. On the plateau the cutoff costs $O(\epsilon)$, dominated by choosing $\mu$ there a sufficiently large multiple of $\epsilon$. The outer ramp is unaltered. This preserves the dominant energy condition. Exterior to the shell the metric can be exactly Reissner-Nordstr\"om.

\smhead{Differentiability}
At a first log at level $n\ge4$ put $\lambda_\pm=\lambda_{n\pm1}$. The logarithmic coefficients obey the homogeneous linear equations. Integrating the affine gauge conditions gives
\begin{align}
 T_{AB}\equiv [r^n\log r]g_{AB}&=(D_A D_B)^{\tf}
 \left(-\frac{4\lambda_-}{n(n-1)}+\frac{4\lambda_+}{n(n+2)}\right),\nonumber\\
 [r^{n-1}\log r]F_{rA}&=D_A\left(\frac{n+1}{n-1}\lambda_-+\frac{n}{n+2}\lambda_+\right),\nonumber\\
 [r^n\log r]F^2&=-4(n+1)(\lambda_-+\lambda_+),\qquad
 [r^{n-2}\log r]R_{rArB}=-\tfrac12 n(n-1)T_{AB}.
 \label{s:regularity}
\end{align}
The scalar follows from $F_{rv}=\partial_r(ra)$ and its unit background value. Neither the gradient nor the traceless Hessian has a kernel at the degrees present here. The metric and scalar are $C^{n-1}$ but fail to be $C^n$, and the two-form is $C^{n-2}$ but fails to be $C^{n-1}$, as exterior limits. At a transverse timelike crossing $r=\dot r_H(\tau-\tau_H)+O((\tau-\tau_H)^2)$. Where $T_{AB}\ne0$, the $(n-2)$nd proper-time derivative of the measured shear diverges logarithmically. The exceptional directions need not be scalar nodes. For $\QQ=(n_1^2-n_2^2)/2,\ \OO=P_3(n_3),\ \DD=0$ the scalar coefficient at the pole is $-80/33$ while $T_{AB}$ vanishes there.

For a two-sided classical collar at level four take an interior ball with $h_0=1/s-1$ and use $r'=-r,\ v'=-v$. The same finite transfer is invertible, including the monopole variation $\delta s_0=-\delta C$. Adjust the interior traces through weight three to match the free affine coefficients with sign $(-1)^n$. The recursion fixes the remaining coefficients through that weight. This joins the metric and field strength with $C^3$ and $C^2$ regularity, respectively.

\section{Keeping the exponents and changing the logarithms}\label{sec:eft}

This section gives two tests of the cancellation for axial data. In the first, a four-derivative interaction leaves the linear exponents unchanged to first order but couples the two towers. The second adds a dynamical scalar.

\smhead{Static electric spectrum}
In a parity-even four-derivative basis after field redefinitions~\cite{Kats:2006xp} write
\begin{equation}
 \mathscr L=R^{(4)}-X+a X^2+d R_{\mu\nu\rho\sigma}F^{\mu\nu}F^{\rho\sigma}
                 +b(F_{\mu\nu}\widetilde F^{\mu\nu})^2,\qquad X=F_{\mu\nu}F^{\mu\nu}.
\end{equation}
We use the curvature convention of a positively curved unit sphere. In a Weyl-tensor basis the coefficients in the same order are $a+d,d,b+d$. The $b$ term drops out in the static electric sector. We follow the branch connected to Einstein-Maxwell theory and work to first order in the couplings. At fixed geometric electric charge, the squared radii of the two-dimensional anti-de Sitter factor and the sphere are
\begin{equation}
 v_1=Q^2+2(a+d),\qquad v_2=r_+^2=Q^2-2a .
\end{equation}
Put $\hat a=a/r_+^2$, $\hat d=d/r_+^2$ and use horizon units below. To obtain the static indicial equation take the second variation on the product geometry. In the spatial metric $h_{ij}$ with $Z=h^{ij}\Phi_i\Phi_j$, the static density up to a divergence is
\begin{equation}
 \sqrt h\left[N R[h]+\frac{2Z}{N}
       +\frac{4a Z^2}{N^3}+\frac{4d}{N^2}D^i\Phi D^j\Phi D_iD_jN\right].
\end{equation}
Vary the logarithms of the lapse, radial scale and sphere radius and the fractional potential with weight $r^c Y_{\ell m}$, in a diagonal polar gauge with round conformal angular metric. Pair with weight $r^{-1-c}\bar Y_{\ell m}$. For $J=\ell(\ell+1)$, $u=c(c+1)$ and $\ell\ge2$, the determinant up to an overall normalization is
\begin{equation}
 64J(J-2)(1+10\hat a+8\hat d)\,
 [u-\ell(\ell-1)][u-(\ell+1)(\ell+2)] .
\end{equation}
The regular dipole has $c=2$ after removing the remaining angular gauge freedom. Both the explicit interactions and the changed background enter these cancellations. For comparison with the dimension-dependent shifts and the rotating problem see Refs.~\cite{HKRS2023Kerr,Acharya:2025ojn,HKRS2024KN}. The static polar sector here does not exhaust the rotating perturbations.

\smhead{Mixing on the exterior}
The background away from the product throat has a spherical correction at level one. Two powers of it can turn the slow solution into the fast solution of the same degree. In a Frobenius expansion solve the slow root and the next coefficient. At the fast root $c_f=\ell+1$ let $v_f,w_f$ be right and left null vectors of the indicial matrix $\mathsf M(c_f)$ and $S$ the residual of the lower terms. The multiplier of $v_f r^{c_f}\log r$ is
\begin{equation}
 -\frac{w_f^{\mathsf T}S}{w_f^{\mathsf T}\mathsf M'(c_f)v_f}.
\end{equation}
For the clock normalized at infinity let $F_\ell r^{\ell-1}$ be the leading linear harmonic of $X$. Defining $\kappa_\ell$ by $X_\ell\supset F_\ell r^{\ell-1}(1+\kappa_\ell r^2\log r)$, the first two projections give
\begin{align}
 F_2=-8\QQ,\qquad &\kappa_2=-\tfrac{24}{35}(20\hat a+31\hat d),\nonumber\\
 F_3=-12\OO,\qquad &\kappa_3=-\tfrac{10}{21}(44\hat a+67\hat d).
 \label{s:eft}
\end{align}
In particular a linear quadrupole contributes
\begin{equation}
 X\supset \frac{192}{35}(20\hat a+31\hat d)\,\QQ\,r^3\log r .
 \label{s:eftlog}
\end{equation}
This term is present even with a common axis for generic couplings. It is a near-horizon logarithm, distinct from the running of asymptotic response coefficients~\cite{Barbosa:2025uau,Noumi:2026shc}. The interpolation
\begin{equation}
 \kappa_\ell=-\frac{6(\ell+2)[4(\ell^2+\ell-1)\hat a+(6\ell^2+6\ell-5)\hat d]}
 {(2\ell+1)(2\ell+3)}
\end{equation}
fits the calculations at $\ell=2,3,4$ and the coefficient of $\hat a$ at $\ell=5$. Only Eq.~\eqref{s:eft} is needed here.

For comparison at a generic direction write $\QQ=\epsilon Q_*$, $\lambda_3+\lambda_5=\epsilon^3 L_*$. The linear term in Eq.~\eqref{s:eftlog} has fourth transverse derivative proportional to $1/r$. The two-derivative cubic logarithm has fourth derivative $-480\epsilon^3L_*\log r+O(1)$. Its logarithm exceeds the magnitude of the $1/r$ term where
\begin{equation}
 r|\log r|>\frac{12}{175\epsilon^2}|20\hat a+31\hat d|
 \left|\frac{Q_*}{L_*}\right| .
\end{equation}
This comparison requires $L_*\ne0$ and refers only to the two specified terms.

\smhead{Splitting the exponents}
For $\mathscr L=R^{(4)}-\mathcal H(X)$ the leading departure from the unshifted roots is governed, to first order in the deformation, by
\begin{equation}
 \Lambda_{\rm eff}=\tfrac12[\mathcal H-X\mathcal H'+\tfrac12X^2\mathcal H'']_{\rm throat}.
\end{equation}
It vanishes for the quartic correction to Maxwell theory and is $4c_6$ for an addition $c_6 X^3$ to the Lagrangian at unit background charge. The two shifts agree with those from a cosmological constant~\cite{HKS2022AdS},
\begin{equation}
 \delta_\ell^-=\frac{4(\ell-1)\ell(\ell+1)}{4\ell^2-1}\Lambda_{\rm eff},
 \qquad
 \delta_\ell^+=\frac{4\ell(\ell+1)(\ell+2)}{(2\ell+1)(2\ell+3)}\Lambda_{\rm eff}.
\end{equation}
For the channels $\QQ^2\OO\to5$, $\QQ^2\OO\to3$ and $\QQ^2\DD\to3$ the input shifts minus the output shift are $1264/1155$, $32/15$ and $104/105$ times $\Lambda_{\rm eff}$, respectively. If the input sum is $\sigma$, the output shift $\delta$ and $\Delta=\sigma-\delta$, the radial solution with its forced part set to zero at $r=1$ replaces the logarithm by
\begin{equation}
 \frac{r^{4+\sigma}-r^{4+\delta}}{\Delta}
 =r^{4+\delta}\log r\,\big[1+O(\Delta\log r)\big].
\end{equation}
The expansion requires $|\Delta\log r|\ll1$. The first-order four-derivative shifts above give no such splitting.

\smhead{Scalar example}
Take $\mathscr L=R^{(4)}-f(\psi)X-2(\partial\psi)^2$ with $f(\psi)=1-2\psi^2+O(\psi^3)$. The scalar roots obey $c(c+1)=\ell(\ell+1)+2$. Two spherical inputs $\psi\simeq\psi_1r$ and a linear quadrupole $\mathcal T r P_2(\cos\theta)$ in $X$ drive the fast quadrupole at $c=3$. Projection gives
\begin{equation}
 X\supset-\tfrac{24}5\mathcal T\psi_1^2\,r^3\log r\,P_2(\cos\theta).
\end{equation}
Here the regular background at $\psi=0$ is unchanged. Both examples show why integer exponents alone cannot protect an axial tide.

\section{Checks and reproducibility}\label{sec:checks}

\smhead{Extracting a moment}
For the triangle set $o_5=(1-9n_3^2)\sin^3\theta\cos3\phi$. At fixed matching scale and mass center form the angular coefficient
\begin{equation}
 f_5(\varrho)=
 \frac{\av{o_5\,\partial_A^2\partial_B N|_{A=B=0}}}{2\av{o_5^2}}.
 \label{s:extract}
\end{equation}
Identify the lower fields, subtract the driven continuation and remove the radial displacement as in Eqs.~\eqref{s:gauge} and \eqref{s:boost}. The independent $\varrho^{-6}$ tail then gives the coefficient of $o_5$ in $D_5$. The formal sign change of $K$ separates the two radial branches. A numerical calculation can instead fit the two radial profiles inside the sources and vary the radial window. Coaxial inputs give a null test. For a test with opposite tilts, replace $o_5$ by $X_5$ and use Eq.~\eqref{s:slope5}.

\smhead{Reproducing the figures}
The public archive~\cite{RNcode} (commit \texttt{ad7c345}) follows the numbering of the first preprint and uses the dimensional gap $K$. Its \texttt{figures} directory covers Figs.~\ref{fig:towers}--\ref{fig:charge}. Figure~\ref{fig:regularity} shows the logarithmic lapse of Eq.~\eqref{s:W3}. In Fig.~\ref{fig:polygons} the triangle shows the sum in Eq.~\eqref{s:tri}. Its zero circle is at $\cos^2\theta=37/399$, whereas the degree-five part alone has a zero at $1/9$. The angular curves added here follow from Eqs.~\eqref{s:angcurve}, \eqref{s:slope5} and \eqref{s:crossover}. The markers in Fig.~\ref{fig:shapes}(b) use the direct solver in \texttt{away\_from\_extremality/route\_a}, projected on $P_3(u)$ and $u(x^2-y^2)$ at six values of $\epsilon$.

\smhead{Two triangle conventions}
The fit in \texttt{route\_a/numerical\_check.py} takes $Q=1$ and $(G_2,E_2)=(-1/2,1/2)$, $(G_3,E_3)=(-5/8,5/8)$. It tests the selected tower in Eq.~\eqref{s:read5}, using 11 signed-radius pairs for the radial tails and eight positive gaps for the extrapolation. Figure~\ref{fig:charge} instead uses purely gravitational inputs. For the coefficient of $o_5$, the limiting lapse moments divided by the ninth power of the gap are
\begin{equation}
 -\frac{76}{24255}\quad\text{(selected tower)},\qquad
 \frac4{11025}\frac{76}{11}\quad\text{(unit gravitational inputs)} .
 \label{s:ratios}
\end{equation}
Their ratio $-5/4$ is the inverse of the factor relating the two products of horizon amplitudes in Sec.~\ref{sec:ext}.

The author directed the use of AI tools in deriving and coding the perturbation equations. Checks included comparing the projected action with direct field equations and matching the exterior result to the throat calculation (Table~\ref{tab:checks}).

\begin{smtable}
\caption{Checks of the calculations. The comparisons use exact arithmetic except for the numerical fits and convergence tests.}
\label{tab:checks}
\renewcommand{\arraystretch}{1.06}
\begin{tabular*}{.98\linewidth}{@{\extracolsep{\fill}}p{.20\linewidth}p{.74\linewidth}@{}}
\hline\hline
Quantity & Comparison\\\hline
Cubic moments & The field equations and quartic action agree on 87 projections. All 117 common-axis vertices tested with input degrees up to three vanish. The extrapolations use 100-digit arithmetic.\\[4pt]
Angular dependence & The six seed maps reproduce the $m=2,3$ inversion. Two vacuum solutions check Eq.~\eqref{s:schw}. The worldline action agrees with Refs.~\cite{Bucciotti:2026ydb,Parra-Martinez:2026uul} in their respective sectors.\\[4pt]
Extremal limit & Throat matching and expansion of the charged moments agree in Eqs.~\eqref{eq:overlap} and \eqref{s:combination}.\\[4pt]
First logarithms & Spin-weighted harmonics and stereographic coordinates give zero for all 14 components at level three. Equations~\eqref{s:level4} and \eqref{s:full5} reproduce all 18 and 22 components at levels four and five.\\[4pt]
Higher levels & The affine and quotient calculations give Eq.~\eqref{s:higher} at symbolic $c$. Series tests cover all azimuths through level eight and polygons through $N=10$.\\[4pt]
Common axis & The Gaussian null series through level nine and the Weyl recurrence agree on the cancellations. Tests of the factorization reach weight 64 for two choices of axis data.\\[4pt]
Exterior & The linear fields solve the four-dimensional equations. Three half turns give a nonzero obstruction in the nonlinear expansion. Differentiating the affine fields gives Eq.~\eqref{s:regularity}.\\[4pt]
Four derivatives & The throat action and the Frobenius equations give the same roots and coefficients~\eqref{s:eft}.\\
\hline\hline
\end{tabular*}
\end{smtable}

\end{document}